\documentclass[12pt]{clear2027}
\jmlrproceedings{}{Preprint}\jmlrvolume{}\jmlrpages{}\jmlryear{}

\usepackage{times}

\usepackage{booktabs,longtable,tikz,adjustbox}
\usepackage{microtype}
\usepackage{capt-of}
\usetikzlibrary{arrows.meta,positioning}
\title[TANI: Tabular Foundation Model Adaptation under Network Interference]{TANI: Tabular Foundation Model Adaptation for Causal Inference under Network Interference}
\newcommand{\pehe}{\operatorname{PEHE}}

\newcommand{\oN}{{\overline{N}}}
\newcommand{\indep}{\mathrel{\perp\!\!\!\perp}}
\newtheorem{assumption}{Assumption}

\clearauthor{%
 \Name{Lei Shi}\nametag{$^{1}$}, \Name{Pengfei Tian}\nametag{$^{2}$}, \Name{David Arbour}\nametag{$^{1}$}, \Name{Tung Mai}\nametag{$^{1}$}, and \Name{Anup Rao}\nametag{$^{1}$}\\
 \addr{$^{1}$Adobe Research, USA}\\
 \addr{$^{2}$Tsinghua University, China}%
}

\begin{document} 
\maketitle 
 
\begin{abstract}
Tabular foundation models (TabFMs) are powerful in-context predictors and have shown 
strong performance on causal inference tasks. Under network interference, 
however, outcomes can depend on both a node's treatment 
and its neighbors' treatments. Estimating direct-
and peer-treatment effects also requires accounting for graph-dependent
confounding. Tabular foundation models may not directly capture these dependencies. 
We study how to use a frozen tabular foundation model as an outcome learner for heterogeneous treatment effect estimation under network interference. We first establish the causal estimands and identification conditions under network interference, which include both direct- and peer-treatment effects and the necessary adjustments for graph-dependent confounding. Then, for estimation, we train a graph encoding adapter that learns to represent the graph structure and neighbor covariates and treatments into features that can be used by the frozen TabFM outcome decoder. The training process is optimized through the frozen TabFM outcome decoder against the target population. At inference time, the adapter encodes graph structure into the input treatments and features, and then feeds them into the frozen TabFM to predict counterfactual outcomes. The whole framework is agnostic to how the graph is structured and how outcomes depend on the treatments and covariates. We evaluate the methods on semi-synthetic network-confounding and interference benchmarks as well as a real-world study, which show stronger performance than many classical estimators.
\end{abstract}

\begin{keywords}
Causal inference, network interference, heterogeneous treatment effects, tabular foundation models, graph neural networks
\end{keywords}

\section{Introduction and related work}
\label{sec:thesis}
\paragraph{Motivation.} Many real-world problems involve estimating causal effects of an intervention from network data. In such applications, a unit's outcome may depend not only on their own intervention and baseline information, but also their neighbors' condition. This is a situation which is usually summarized as network interference \citep{hudgens2008toward}. Therefore, estimating causal effects requires a response surface indexed by both own treatment and neighbor exposure, as well as an adjustment for both own and neighbor covariates.  

Recently, tabular foundation models have been gaining popularity for prediction and causality tasks. TabPFN predicts from a labelled tabular context without updating its weights
on the target task \citep{muller2022pfns,hollmann2025tabpfnv2}. It has proven to be a strong function learner and predictor. Several works also apply it to causal inference tasks with strong performance \citep{balazadeh2025causalpfn,zhang2025tabpfn}. However, a tabular foundation model does not automatically address the issue of network interference in causal inference settings, as they might not capture the graph structure and the neighbor treatment information. In this paper, we study how to adapt a frozen tabular foundation model to estimate own- and peer-treatment contrasts under network interference.

\paragraph{Contributions.} The paper makes three contributions. First, we formulate own- and peer-treatment contrasts using an exposure map and a graph-conditioned outcome model.  We state the identification assumptions and results that motivate the estimation strategy of these causal effects. Second,  we propose a lightweight graph adapter that learns representations of network structure and neighbor information for a frozen TabFM outcome decoder. We train the adapter on the target task using factual-outcome gradients propagated through the frozen decoder, while the decoder's pretrained weights remain unchanged. With a known exposure mapping, the adapter learns graph-covariate representations and takes exposure as an explicit input; when the mapping is unknown, an additional treatment encoder learns a representation of local treatment assignments. The resulting outcome learner supports counterfactual queries for own- and peer-treatment effects without prescribing fixed graph summaries.
Third, we implement the graph adapter with a variety of GNN architectures and evaluate it against deterministic graph-summary baselines and classical estimators on semi-synthetic network-confounding and interference benchmarks. We also apply the method to a real-world study of peer effects in a social network. These extensive numerical studies show that the proposed method achieves strong performance over many classical estimators.

\paragraph{Related work.} 
 
Tabular foundation models are pretrained on large collections of synthetic or real tabular tasks and then predict on new datasets in context, without updating the backbone weights. Building on prior-data fitted networks \citep{muller2022pfns}, representative models include TabPFN \citep{hollmann2023tabpfn,hollmann2025tabpfnv2,grinsztajn2026tabpfn}, TabICL \citep{qu2025tabicl}, and LimiX \citep{zhang2025limix}; CausalPFN \citep{balazadeh2025causalpfn} extends this paradigm to treatment-effect estimation through causal pretraining priors. This line of work motivates our use of a frozen tabular decoder as an outcome learner, while we separately adapt it to graph-conditioned causal queries.

Graph-to-tabular methods adapt pretrained tabular foundation models to graph prediction. G2T-FM combines neighborhood aggregates and structural embeddings \citep{eremeev2025g2tfm}, while TAG \citep{hayler2025tag} and TabPFN-GN \citep{choi2025tabpfngn} likewise use graph-derived tabular features for node classification. These methods primarily rely on predefined features. GraphPFN \citep{eremeev2026graphpfn} instead inserts trainable graph-aware adapters into LimiX transformer blocks \citep{zhang2025limix} and uses additional synthetic graph pretraining. We target exposure-conditioned causal outcome estimation rather than node classification. Our graph encoder learns node-attribute and network representations through a frozen TabPFN decoder, enabling task-specific, end-to-end training without changing the decoder's weights or architecture or requiring graph-specific foundation-model pretraining.
 
Neural treatment-effect estimators have been studied extensively. In classical settings without interference, popular methods include TARNet and CFR \citep{shalit2017cfr}, which learn representations for counterfactual outcome prediction. For network data, the Network Deconfounder \citep{guo2020network} uses graph-based adjustment for individual effects, NetEstimator \citep{jiang2022netest} models individual and peer treatments through graph representations, and RRNet \citep{cai2023generalization} combines joint propensity-score reweighting with integral-probability-metric representation balancing, motivated by generalization bounds under interference. Among tabular foundation models, CausalPFN \citep{balazadeh2025causalpfn} uses synthetic causal pretraining to estimate individual effects; Do-PFN \citep{robertson2026pfn} pretrains on diverse structural causal models to predict conditional interventional distributions from observational data without knowing the causal graph. General-purpose TabPFN has also been studied for causal inference \citep{zhang2025tabpfn}. We bridge specialized network causal estimators and tabular foundation models, typically studied without interference, by combining graph-aware representation learning with a frozen TabPFN backbone for heterogeneous treatment effects under network interference.

\section{Setup: network effects under interference}
\label{sec:application}
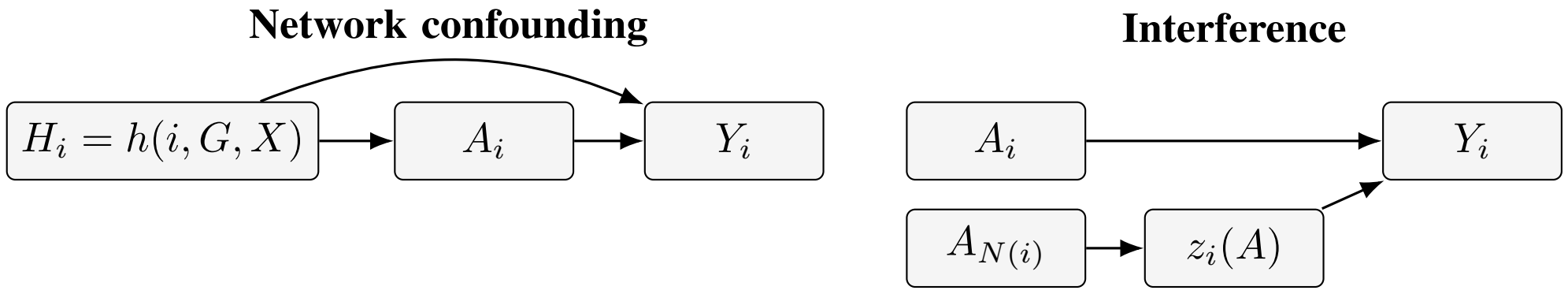
\begin{figure}[ht!]
\centering
\small
\begin{adjustbox}{max width=\linewidth}
\begin{tikzpicture}[
  var/.style={draw, rounded corners=2pt, align=center, minimum height=6.5mm,
              minimum width=15mm, fill=gray!8},
  arr/.style={-{Latex[length=2mm]}, semithick},
  lab/.style={font=\scriptsize, align=center, text width=4.5cm}]
\path[use as bounding box] (-.8,-1.05) rectangle (11.8,1.45);
\node[lab, font=\small\bfseries, text width=4.5cm] at (2.4,1.05) {Network confounding};
\node[var] (hx) at (0,.1) {$H_i=h(i,G,X)$};
\node[var] (ha) at (2.7,.1) {$A_i$};
\node[var] (hy) at (4.8,.1) {$Y_i$};
\draw[arr] (hx) -- (ha);
\draw[arr] (hx) to[bend left=22] (hy);
\draw[arr] (ha) -- (hy);
\node[lab, font=\small\bfseries, text width=4.5cm] at (9,1.05) {Interference};
\node[var] (it) at (7,.1) {$A_i$};
\node[var] (ia) at (7,-.8) {$A_{N(i)}$};
\node[var] (iz) at (9,-.8) {$z_i(A)$};
\node[var] (iy) at (11,.1) {$Y_i$};
\draw[arr] (it) -- (iy);
\draw[arr] (ia) -- (iz);
\draw[arr] (iz) -- (iy);
\end{tikzpicture}
\end{adjustbox}
\caption{Two roles for the graph in the causal application. $N(i)$ denotes the neighbors of unit $i$. $z_i(A)$ is the exposure mapping summarizing the treatments of unit $i$'s neighbors.}
\label{fig:causal-settings}
\end{figure}

Let $G=(V,E)$ be an observed graph with node covariates $X_i$, observed
treatments $A_i\in\{0,1\}$, and observed outcomes $Y_i$.  A node's outcome may depend on
its own treatment and on a fixed summary $z_i$ of its neighbors' treatments, which is usually called the exposure mapping \citep{aronow2017estimating}.
Changing own treatment at fixed peer exposure or changing peer exposure at fixed own
treatment defines two distinct outcome contrasts, which is called own- and peer-treatment contrasts, respectively. Figure~\ref{fig:causal-settings} presents two roles for the network in the causal application.  The left panel suggests that the network can induce confounding through a graph-derived covariate set that affects both own treatment and outcome.  The right panel shows that the network can also induce interference through a neighbor-treatment exposure that affects the outcome.  


\subsection{Estimands}
\label{sec:estimands}
We take a structural causal model (SCM) view of the data-generating process
(DGP) \citep{pearl2009causality}, following its use for network data in
\citet{ogburn2024causal}.  The network $G=(V,E)$ is fixed, and we observe a single realization
of covariates $\boldsymbol{X}=(X_i)_{i\in V}$, treatments
$\boldsymbol{A}=(A_i)_{i\in V}$, and outcomes $\boldsymbol{Y}$ on it.  Let
$U_{X,i}$, $U_{A,i}$, and $U_{Y,i}$ be unobserved exogenous variables; all
probability statements refer to the law induced by
$\boldsymbol{U}=(U_{X,i},U_{A,i},U_{Y,i})_{i\in V}$, with $G$ held fixed.
Write $N(i)$ for the neighbors of $i$, $d_i=|N(i)|$, $\oN(i)=\{i\}\cup N(i)$,
and $\boldsymbol{A}_{N(i)}\in\{0,1\}^{d_i}$ for the neighbors' treatments,
ordered by a fixed labeling of $V$.  Under general interference, the SCM is
\begin{equation}\label{eq:scm}
  X_i=f_{X,i}(U_{X,i}),\qquad
  A_i=f_{A,i}(\boldsymbol{X},G,U_{A,i}),\qquad
  Y_i=f_{Y,i}(\boldsymbol{A},\boldsymbol{X},G,U_{Y,i}).
\end{equation}
Treatment and outcome may depend on the whole covariate matrix and the graph,
so graph-derived quantities can confound $A_i$ and $Y_i$, and a unit's
outcome may depend on every unit's treatment.

Following the policy-relevant estimands of
\citet{hudgens2008toward} and \citet{bargagli2025heterogeneous}, we intervene
on a unit's own treatment while the other units' treatments follow a
randomized policy.
\begin{definition}[Policy intervention]\label{def:policy}
For $p\in[0,1]$, the Bernoulli policy $\pi_p$ assigns treatments
independently with probability $p$; on a neighborhood it has probability mass
$\pi_p(\boldsymbol{a}_{N(i)})=p^{|\boldsymbol{a}_{N(i)}|}(1-p)^{d_i-|\boldsymbol{a}_{N(i)}|}$,
where $|\boldsymbol{a}_{N(i)}|$ is the number of ones.  Let
$\tilde{\boldsymbol{A}}_{-i}$ have i.i.d.\ $\mathrm{Bernoulli}(p)$
coordinates and be independent of $\boldsymbol{U}$.  The outcome of unit $i$
under $\operatorname{do}(A_i=a)$ and policy $\pi_p$ on the other units is
\[
 Y_i^{\operatorname{do}(A_i=a),\pi_p}
 =f_{Y,i}\bigl(a,\tilde{\boldsymbol{A}}_{-i},\boldsymbol{X},G,U_{Y,i}\bigr).
\]
\end{definition}
The stochastic-interventional conditional mean of unit $i$ is
$\mu_i(a,p,\boldsymbol{X})=\mathbb{E}[Y_i^{\operatorname{do}(A_i=a),\pi_p}
\mid\boldsymbol{X}]$, and the own-treatment conditional average treatment
effect (CATE) and the peer CATE are
\begin{align*}
 \tau_{D,i}(\boldsymbol{x};p)=\mu_i(1,p,\boldsymbol{x})-\mu_i(0,p,\boldsymbol{x}),\quad
 \tau_{S,i}(\boldsymbol{x};a,p_1,p_0)=\mu_i(a,p_1,\boldsymbol{x})-\mu_i(a,p_0,\boldsymbol{x}).
\end{align*}
The own CATE switches $i$'s treatment while the other units follow $\pi_p$;
the peer CATE holds $i$'s treatment at $a$ and raises the others' treatment
probability from $p_0$ to $p_1$.  Both average over the policy and the
exogenous outcome variables.

\subsection{Identification}\label{sec:identification}
The general form \eqref{eq:scm} cannot be learned from one realization
without restricting how other units' treatments and covariates enter the
outcome.  We impose the following assumptions.
\begin{assumption}[Neighborhood interference]\label{as:nbr}
For every $i\in V$, $f_{Y,i}(\boldsymbol{a},\boldsymbol{x},G,u)=
f_{Y,i}(\boldsymbol{a}',\boldsymbol{x},G,u)$ whenever
$\boldsymbol{a}_{\oN(i)}=\boldsymbol{a}'_{\oN(i)}$.
\end{assumption}
Under Assumption~\ref{as:nbr}, we write $Y_i(a,\boldsymbol{a}_{N(i)})=
f_{Y,i}(a,\boldsymbol{a}_{N(i)},\boldsymbol{X},G,U_{Y,i})$ for the potential
outcome under $\operatorname{do}(A_i=a,\boldsymbol{A}_{N(i)}=\boldsymbol{a}_{N(i)})$;
consistency, $Y_i=Y_i(A_i,\boldsymbol{A}_{N(i)})$, holds by construction of
the SCM.

\begin{assumption}[Shared outcome mechanism]\label{as:shared}
There exists a measurable map $h$ with $H_i=h(i,G,\boldsymbol{X})$, such that
$d_i$ is a function of $H_i$, and a measurable function $f_Y$ such that, for
every $i\in V$,
$
 f_{Y,i}(a,\boldsymbol{a}_{N(i)},\boldsymbol{X},G,u)=f_Y(a,\boldsymbol{a}_{N(i)},X_i,H_i,u).
$
\end{assumption} 
$H_i$ summarizes the network information that enters $i$'s outcome (e.g.,
degree, neighbors' covariates); units with equal $(X_i,H_i)$ share an outcome
mechanism, which allows pooling.

\begin{assumption}[Exposure mapping]\label{as:exposure}
There exists a measurable map $g$ with $z_i=g(\boldsymbol{A}_{N(i)})$ and a
measurable $\bar f_Y$ such that $f_Y(a,\boldsymbol{a}_{N(i)},x,h,u)=
\bar f_Y(a,g(\boldsymbol{a}_{N(i)}),x,h,u)$.
\end{assumption}
Under Assumption~\ref{as:exposure}, we write $Y_i(a,z)$.  The treated fraction
$g(\boldsymbol{a}_{N(i)})=|\boldsymbol{a}_{N(i)}|/d_i$ is the standard
pre-specified mapping \citep{aronow2017estimating}; a misspecified mapping
changes the interpretation of the estimands \citep{savje2024causal}, so we
consider both pre-specified and learned mappings.  The policy induces the
exposure law
\[
 \rho_{p,i}(z)=\sum_{\boldsymbol{a}_{N(i)}:\,g(\boldsymbol{a}_{N(i)})=z}
 \pi_p(\boldsymbol{a}_{N(i)});
\]
for the treated fraction, $d_i\cdot z_i\sim\mathrm{Binomial}(d_i,p)$.
Identification also requires no unmeasured confounding and positivity
\citep{bargagli2025heterogeneous}.
\begin{assumption}[No unmeasured confounding]\label{as:noise} $(U_{X,i}, U_{A,i}, U_{Y,i})$ are independent and identically distributed across $i\in V$, and
$(U_{Y,i})_{i\in V}\indep\bigl((U_{X,j})_{j\in V},(U_{A,j})_{j\in V}\bigr)$.
\end{assumption}
Treatment may depend on all covariates and the graph, but not on latent
factors that also affect outcomes.

\begin{assumption}[Positivity]\label{as:pos}
For every $i\in V$, $a\in\{0,1\}$, and every $z$ with
$P\bigl(g(\tilde{\boldsymbol{A}}_{N(i)})=z\bigr)>0$ under $\pi_p$,
$P(A_i=a,z_i=z\mid X_i,H_i)>0$ almost surely.
\end{assumption}
Every own treatment and exposure level the policy can produce must occur
among units with the same $(X_i,H_i)$ (see Appendix~\ref{sec:overlap}).
Under Assumptions~\ref{as:nbr}--\ref{as:noise}, $\mu_i(a,p,\boldsymbol{x})=
\mu(a,p,x_i,h_i)$ with
$\mu(a,p,x,h)=\mathbb{E}\bigl[Y_i^{\operatorname{do}(A_i=a),\pi_p}\bigm|
X_i=x,H_i=h\bigr]$ (see the proof).  The CATEs thus reduce to shared functions
$\tau_D(x,h;p)$ and $\tau_S(x,h;a,p_1,p_0)$, which a graph-augmented outcome
model can learn across units.

\begin{theorem}[Identification through an exposure mapping]\label{thm:exposure}
Suppose Assumptions~\ref{as:nbr}--\ref{as:pos} hold, $\bar f_Y(a,z,x,h,\cdot)$
is $P_U$-integrable for all $(a,z,x,h)$, where $P_U$ is the common law of the
$U_{Y,i}$, and $Y_i$ and $Y_i^{\operatorname{do}(A_i=a),\pi_p}$ are integrable.  Define 
$
 Q(a,z,x,h)=\int\bar f_Y(a,z,x,h,u)\,P_U(du). 
$ 
Then, for every $i\in V$, $a\in\{0,1\}$, $p\in[0,1]$, and every $z$ with
$\rho_{p,i}(z)>0$,
\begin{equation}\label{eq:id-regression}
 \mathbb{E}\bigl[Y_i\bigm|A_i=a,z_i=z,X_i,H_i\bigr]=Q(a,z,X_i,H_i)
 \quad\text{a.s.},
\end{equation}
and
\begin{equation}\label{eq:id-exposure}
 \mu(a,p,X_i,H_i)=\sum_{z}\rho_{p,i}(z)\,Q(a,z,X_i,H_i)\quad\text{a.s.}
\end{equation}
The regression $Q$ does not depend on $i$, and $\rho_{p,i}$ depends on $i$
only through $d_i$.  Hence $\mu$, $\tau_D$, and $\tau_S$
are identified from the observed regression of $Y_i$ on $(A_i,z_i,X_i,H_i)$,
pooled across units.
\end{theorem}

Theorem~\ref{thm:exposure} specifies what a graph-augmented outcome learner
must predict: a consistent learner of $Q$ on rows $(X_i,H_i,A_i,z_i,Y_i)$,
combined with the known $\rho_{p,i}$, yields consistent conditional effects,
and their averages yield population effects.  With a known exposure mapping,
the learner needs a prescribed or learned covariate representation $H_i$;
with an unknown mapping, it must also learn a representation of the
neighbors' treatments.  In observational applications,
Assumptions~\ref{as:shared} and~\ref{as:exposure}--\ref{as:pos} are
substantive and untestable.
 
\section{Methodology: frozen TabPFN for network-effect estimation}
\label{sec:implementation} 
Theorem~\ref{thm:exposure} reduces effect estimation to learning a single
outcome regression $Q(a,z,x,h)$ pooled across nodes, which requires a
graph representation $H_i$ that carries the response-relevant network
information.  We estimate $Q$ with a frozen tabular foundation model
and propose to \emph{learn} $H_i$ with a graph adapter: a graph encoder
trained through the frozen TabFM decoder, so that the foundation model's prior
shapes which graph features are extracted while its weights stay fixed
(Section~\ref{sec:adapters}).  Prescribed graph features, the standard way to
give tabular models network information, are the special case of an
untrained, fixed encoder and serve as our main baseline
(Remark~\ref{rem:fixed-features}).  Appendix~\ref{sec:unknown-exposure}
extends the adapter to an unknown exposure mapping.

\subsection{Tabular foundation models as outcome learners}
Tabular foundation models such as TabPFN are in-context predictors.  A
transformer is pretrained offline on a large distribution of synthetic tabular
tasks; at inference it maps a labelled context set and unlabelled query rows
to predictions in a single forward pass, without updating its weights on the
target task \citep{muller2022pfns,hollmann2025tabpfnv2}.  We use TabPFN as an
S-learner.  The context consists of the observed rows $(r_i,Y_i)$ of the
outcome-labelled nodes, with $r_i=[X_i,H_i,A_i,z_i]$, and the prediction at a
query row estimates $Q(A_i,z_i,X_i,H_i)$.  Effects are differences of
counterfactual queries at the same node: the own effect changes $A_i$ from 0
to 1 at the observed $z_i$, and the peer effect holds $A_i=a$ and moves $z_i$
from $p_0$ to $p_1$.  Querying at the policy levels $z=p$ rather than averaging
over $\rho_{p,i}$ is exact when $Q$ is affine in $z$, as in our simulators;
otherwise it is an approximation.

The pretraining prior does not encode graph confounding or interference.  That
information must enter through $H_i$ and $z_i$, and the identification
assumptions of Section~\ref{sec:identification} are still required.  The
released GraphPFN \citep{eremeev2026graphpfn} is a graph in-context predictor;
we query it counterfactually in the same way as a baseline, but it is not
causally fine-tuned.

\subsection{Proposed method: graph adapters trained through a frozen decoder}
\label{sec:adapters}
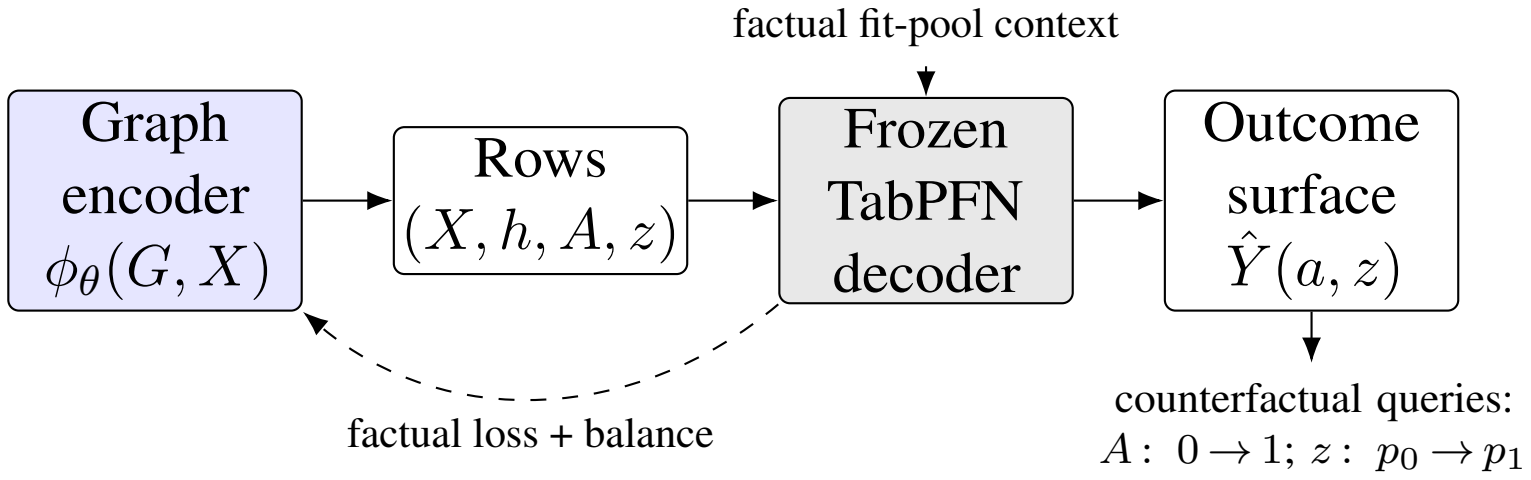
\begin{figure}[t]
\centering
\begin{adjustbox}{max width=\linewidth}
\begin{tikzpicture}[>=Latex,
  block/.style={draw, rounded corners=2pt, align=center, text width=18mm,
                minimum height=8mm, inner sep=2pt},
  frozen/.style={block, fill=gray!18}, train/.style={block, fill=blue!10},
  small/.style={font=\scriptsize, align=center}]
  \path[use as bounding box] (-1.1,-1.6) rectangle (10.4,1.7);
  \node[train] (enc) at (0,0) {Graph encoder\\$\phi_\theta(G,X)$};
  \node[block] (row) at (2.55,0) {Rows\\$(X,h,A,z)$};
  \node[frozen] (pfn) at (5.1,0) {Frozen\\TabPFN decoder};
  \node[block] (pred) at (7.65,0) {Outcome surface\\$\hat Y(a,z)$};
  \node[small] (ctx) at (5.1,1.15) {factual fit-pool context};
  \node[small, text width=31mm] (query) at (7.65,-1.5)
    {counterfactual queries: $A\!:\,0\!\to\!1$; $z\!:\,p_0\!\to\!p_1$};
  \draw[->] (enc) -- (row);
  \draw[->] (row) -- (pfn);
  \draw[->] (pfn) -- (pred);
  \draw[->] (ctx) -- (pfn);
  \draw[->] (pred) -- (query);
  \draw[->, dashed] (pfn.south west) to[out=-140,in=-40]
    node[small, below, pos=.52] {factual loss + balance} (enc.south east);
\end{tikzpicture}
\end{adjustbox}
\caption{Graph adapter trained through a frozen TabPFN outcome decoder.  Only
$\theta$ is updated; $z_i$ is a fixed no-self neighbor-treatment exposure.}
\label{fig:adapter}
\end{figure}

We learn the graph representation with an encoder
$h_i^X=\phi_\theta(G,\boldsymbol{X})_i$ placed in front of a frozen TabPFN
decoder and trained through it (Figure~\ref{fig:adapter}).  Only the encoder
is fitted to the target graph; the foundation model is never fine-tuned.  We use GCN \citep{kipf2017gcn}, GAT \citep{velickovic2018gat}, GIN \citep{xu2019gin}, and PNA encoders
\citep{corso2020pna}.  The encoder sees
only covariates $\boldsymbol{X}$ and network $G$.  The exposure $z_i$, computed from neighbors'
treatments without node $i$'s own, stays an explicit input rather than a
learned function of the treatment vector.  This preserves the meaning of the
two interventions: an own-treatment query changes $A_i$ at fixed $z_i$, and a
peer query changes $z_i$ at fixed $A_i$.

\paragraph{Objective.}
Let $\mathcal{F}$ be the outcome-labelled fit pool, split once into a validation set
$\mathcal{F}_{\rm val}$ (20\% of $\mathcal{F}$) and a training pool $\mathcal{F}\setminus \mathcal{F}_{\rm val}$.  At
update $r$, we sample a labelled context $C_r$ of at most 700 nodes and a
query set $Q_r$ of at most 256 nodes from $\mathcal{F}\setminus \mathcal{F}_{\rm val}$, and form
rows
\[
 u_i(\theta)=[X_i,\tilde h_i^X,A_i,\tilde z_i],\qquad
 \tilde h_i^X=\operatorname{LN}\bigl(\phi_\theta(G,\boldsymbol{X})_i\bigr),
\]
where $\operatorname{LN}$ is layer normalization of each node's embedding
without learned affine parameters.  The outcome and exposure enter in
standardized form,
\[
 \tilde Y_i=\frac{Y_i-m_Y}{s_Y},\qquad \tilde z_i=\frac{z_i-m_z}{s_z},
\]
where $m_Y$ and $s_Y$ are the mean and standard deviation of $\{Y_j:j\in\mathcal{F}\}$
over the labelled fit pool, and $m_z$ and $s_z$ are those of $\{z_j:j\in V\}$
over all nodes, which uses only treatments and no outcome labels.  Exposure values in
counterfactual queries are mapped by the same affine transform, and predicted
contrasts are multiplied by $s_Y$ to return to the outcome scale.  The decoder
$f_{\rm PFN}$ is a single-estimator differentiable TabPFN of the same version
as the final decoder, conditioned on $\{(u_j(\theta),\tilde Y_j):j\in C_r\}$.
We optimize only $\theta$:
\[
\begin{aligned}
 \min_\theta\quad &\frac{1}{|Q_r|}\sum_{i\in Q_r}
 \left[\tilde Y_i-f_{\rm PFN}\!\left(u_i(\theta)\,;\,
 \{(u_j(\theta),\tilde Y_j)\}_{j\in C_r}\right)\right]^2\\
 &+\lambda\,\operatorname{MMD}^2\!\left(
 \{\tilde h_i^X\}_{i\in Q_r:A_i=1},\{\tilde h_i^X\}_{i\in Q_r:A_i=0}\right).
\end{aligned}
\]
Gradients flow through the encoder representations of both context and query
rows; the TabPFN weights, factual labels, and exposure map stay fixed.  We
keep the checkpoint with the lowest validation objective (factual error plus
the same penalty on $F_{\rm val}$, with a fixed fit-pool context).

\paragraph{Why balance representations?}
Because $h^X$ depends only on $(G,\boldsymbol{X})$, its treated--control
discrepancy measures residual association between the learned covariates and
the observed treatment.  Penalizing it asks the frozen decoder to work on a
representation with less treatment-group shift, while the factual loss keeps
outcome-predictive graph information.  This mirrors representation balancing
in CFR \citep{shalit2017cfr}; here its role is to regularize counterfactual
extrapolation by a frozen decoder.

\paragraph{Final decoder and implementation.}
After selection, the encoder is frozen, and an ordinary TabPFN with its default
ensemble is conditioned on all fit-pool rows $[X_i,h_i^X,A_i,z_i]$; this
decoder answers every counterfactual query in the experiments.  The MMD uses
an RBF kernel summed over bandwidths of $.5$, 1, 2, and 4 times the median
pairwise squared distance, and is set to zero when either arm has fewer than
two query nodes; $\lambda=3$.  Encoders are trained with Adam and gradient-norm
clipping, after a 200-step warm start toward the leading principal components
of the diffusion features.  Appendix~\ref{app:configuration} lists all
settings.  

\begin{remark}[Prescribed graph features as a fixed-encoder baseline]\label{rem:fixed-features}
The natural alternative to a learned encoder is a fixed one: augment each
node's covariates with prescribed functions of the observed graph, the standard
way to give tabular models network information
\citep{eremeev2025g2tfm,hayler2025tag,choi2025tabpfngn}.  These blocks
replace $h_i^X$ in the same decoder rows and need no training.  Let
$\bar X_i=d_i^{-1}\sum_{j\in N(i)}X_j$, $S_i=\sum_{j\in N(i)}X_j$, and let $P$
be the row-normalized adjacency matrix.  We use five covariate blocks:
\emph{raw}, $X_i$ only; \emph{aggregate}, $[X_i,\bar X_i]$; \emph{aggsum},
$[X_i,S_i,\log(1+d_i)]$; \emph{aggsumlog}, the same with $S_i$ replaced by
$\operatorname{sign}(S_i)\log(1+|S_i|)$ to temper high-degree nodes; and
\emph{diffusion}, $[X_i,(PX)_i,(P^2X)_i,(P^3X)_i]$.  Each block fixes in
advance which graph functional the decoder can use: it suffices when that
functional is the response-relevant one, but if the response depends on a
functional the block omits, no amount of data recovers it.  This limitation
motivates the learned adapter.
\end{remark}

\section{Numerical experiments}
\label{sec:experiments}

\subsection{Overview of experiments}

\paragraph{Experimental questions.} We use semi-synthetic experiments: the
network structures are real, but treatments and outcomes are simulated, so
estimates can be scored against known effects under realistic network
dependence.  Experiment~1 asks how well methods handle graph-dependent
confounding without interference, following \citet{guo2020network}.
Experiment~2 adds treatment interference and evaluates peer effects,
following \citet{jiang2022netest}.  Experiment~3 makes both effects depend on
nonlinear, dispersion-sensitive, and multi-hop graph functionals, to test
whether performance carries over to complex heterogeneity.

\paragraph{Methods compared.}
Our proposed method is TabPFN-v3 \citep{grinsztajn2026tabpfn} with a learned
graph adapter (Section~\ref{sec:adapters}), using GCN, GAT, GIN, or PNA
encoders.  The foundation-model baselines are TabPFN-v3 with the prescribed
raw, aggregate, and diffusion blocks (Remark~\ref{rem:fixed-features});
CausalPFN \citep{balazadeh2025causalpfn} with the same blocks; and GraphPFN
\citep{eremeev2026graphpfn}, queried counterfactually through its released
in-context bridge.  The network-causal baselines are NetDeconfounder, the
public \texttt{GCN\_DECONF} implementation of \citet{guo2020network} with
treatment-specific heads and a Wasserstein representation penalty;
NetEstimator \citep{jiang2022netest}, which adds treatment and exposure
adversarial discriminators to a graph encoder; RRNet, which adds propensity
reweighting and Wasserstein regularization; and the graph-free TARNet and
CFR \citep{shalit2017cfr}.  NetEstimator and RRNet are structurally matched
reruns under our protocol, not reproductions of published split-specific
numbers.  A peer effect requires an outcome surface that takes the exposure
$z_i$ as input, so for Experiments~2 and~3 we use the released interference
variants of NetDeconfounder, TARNet, and CFR.  Raw TabPFN has no exposure
input, and CausalPFN returns a CATE rather than an outcome surface, so both
estimate individual effects only.  In Experiment~1 the foundation models
receive a 100-dimensional truncated SVD of the sparse covariates, and the
MLP/GNN baselines the full covariates (settings in
Appendix~\ref{app:configuration}).

\paragraph{Estimands and metric.}
We write $\tau_{D,i}=\tau_{D,i}(\boldsymbol{X};p)$ and
$\tau_{S,i}(0;p_1,p_0)=\tau_{S,i}(\boldsymbol{X};0,p_1,p_0)$ for the own and
peer CATEs of Section~\ref{sec:estimands} evaluated at the observed
covariates, and call them the individual (own) effect and the peer effect.
Experiment~1 uses the released potential outcomes of
\citet{guo2020network}, which do not vary neighbors' treatments, so its only
target is the individual effect, which reduces to $\tau_{D,i}=Y_i(1)-Y_i(0)$.
Experiments~2--4 target $\tau_{D,i}$ and $\tau_{S,i}(0;p_1,p_0)$ with
$(p_0,p_1)=(.2,.7)$.  In these simulators the outcome noise is additive, so
both effects are deterministic functions of $(\boldsymbol{X},G)$;
by the reduction in Section~\ref{sec:identification}, they also equal
$\tau_D(X_i,H_i;p)$ and $\tau_S(X_i,H_i;0,p_1,p_0)$ whenever $H_i$ contains
the graph statistics that the DGP uses.  We score an estimate $\hat\tau_i$ of
$\tau_i$ (either $\tau_{D,i}$ or $\tau_{S,i}$) by the precision in estimation
of heterogeneous effects,
\[
 \pehe(\hat\tau,\tau)=
 \sqrt{n_{\rm test}^{-1}\textstyle\sum_{i\in\rm test}(\hat\tau_i-\tau_i)^2}.
\]

\paragraph{Protocol.}
In each realization, nodes are split into a common 80\% fit pool and 20\%
test pool.  The setting is transductive: all methods observe the topology,
covariates, and treatments of the complete graph, but never test outcomes.
Trainable methods select on validation nodes from the fit pool;
frozen methods condition on all fit-pool outcomes.  Intervals are paired
95\% $t$ intervals over realizations.



\subsection{Experiment 1: Semi-synthetic network confounding}
Experiment~1 tests whether graph representations improve individual-effect
estimation when there is network confounding but no interference. 

\paragraph{DGP.} We use the ten released realizations per setting of
\citet{guo2020network} on the BlogCatalog and Flickr social networks.  Own
and neighbors' text topics confound a logistic treatment assignment and the
outcome; $\kappa\in\{.5,1,2\}$ sets the strength of the network part of the
confounding.  The individual effect is heterogeneous and noise-free, and
neighbors' treatments do not enter the outcome, so there is no interference.
Appendix~\ref{app:dgp-exp1} gives the full specification.

\paragraph{Results.} Table~\ref{tab:pehe-exp1} reports all methods.
Without graph features, TabPFN-v3 trails NetDeconfounder in every column;
adding the prescribed aggregate or diffusion block cuts its error by
35--55\%.  The best learned adapter (GCN or PNA) achieves the lowest PEHE
in every column, 15--29\% below the best prescribed block and below every
network-causal baseline, whereas GAT and GIN are consistently worse than
the best prescribed block.  CausalPFN with the same blocks is markedly
worse than TabPFN-v3, and GraphPFN trails NetDeconfounder in every setting.
Conventional learners gain nothing from the same blocks
(Appendix~\ref{app:exp1-more}).
 

\begin{table}[ht!]
\centering\small
\caption{Experiment~1 native-pipeline test PEHE on BlogCatalog and Flickr:
TabPFN-v3 with fixed-graph feature blocks and learned graph adapters,
CausalPFN with fixed-graph feature blocks, GraphPFN, and external baselines.
Mean (sample SD) over ten realizations; lower is better; bold marks the
lowest mean in each column. }
\label{tab:pehe-exp1} 
\begin{adjustbox}{max width=\linewidth}
\begin{tabular}{lrrrrrr}
\toprule
& \multicolumn{3}{c}{BlogCatalog} & \multicolumn{3}{c}{Flickr}\\
\cmidrule(lr){2-4}\cmidrule(lr){5-7}
Method & $\kappa=.5$ & $\kappa=1$ & $\kappa=2$ & $\kappa=.5$ & $\kappa=1$ & $\kappa=2$\\
\midrule
\multicolumn{7}{l}{\emph{TabPFN-v3, fixed graph features}}\\
\quad raw & 5.82 (3.11) & 7.60 (2.32) & 17.92 (5.65) & 7.65 (1.19) & 13.82 (2.72) & 25.87 (3.61)\\
\quad aggregate & 3.74 (1.68) & 4.61 (0.92) & 8.61 (1.92) & 4.55 (0.94) & 6.95 (0.84) & 13.20 (1.80)\\
\quad diffusion & 3.70 (1.64) & 4.59 (0.95) & 8.62 (1.92) & 4.45 (0.86) & 6.64 (0.87) & 12.16 (1.17)\\
\midrule
\multicolumn{7}{l}{\emph{TabPFN-v3, learned graph adapter}}\\
\quad GCN & \textbf{3.00 (1.48)} & 3.52 (0.96) & 6.11 (2.12) & 3.88 (0.78) & 5.53 (0.95) & 9.48 (0.93)\\
\quad GAT & 5.18 (2.64) & 6.54 (1.59) & 15.50 (4.93) & 5.25 (0.79) & 9.11 (2.21) & 16.45 (1.76)\\
\quad GIN & 4.55 (3.00) & 5.62 (1.78) & 13.15 (7.14) & 4.66 (1.51) & 7.37 (1.65) & 13.76 (5.05)\\
\quad PNA & 3.09 (1.56) & \textbf{3.47 (1.07)} & \textbf{6.11 (2.00)} & \textbf{3.80 (0.79)} & \textbf{5.19 (0.72)} & \textbf{8.91 (1.46)}\\
\midrule
\multicolumn{7}{l}{\emph{CausalPFN, fixed graph features}}\\
\quad raw & 6.06 (3.27) & 8.72 (2.83) & 19.21 (6.48) & 8.36 (1.04) & 15.18 (2.87) & 28.96 (4.18)\\
\quad aggregate & 5.67 (2.88) & 8.14 (2.35) & 18.10 (5.89) & 7.27 (0.98) & 12.92 (1.36) & 25.27 (2.65)\\
\quad diffusion & 5.64 (2.83) & 8.06 (2.29) & 17.94 (5.61) & 7.39 (0.88) & 13.00 (1.09) & 25.71 (2.66)\\
\midrule
GraphPFN & 5.67 (4.49) & 5.49 (2.41) & 14.17 (7.26) & 4.97 (0.86) & 7.67 (0.94) & 13.81 (2.07)\\
\midrule
\multicolumn{7}{l}{\emph{Classical baselines}}\\
\quad NetDeconfounder & 4.75 (2.91) & 4.25 (1.51) & 8.92 (3.60) & 4.33 (0.86) & 5.57 (0.71) & 9.53 (2.08)\\
\quad NetEstimator & 7.64 (5.03) & 7.76 (2.84) & 18.43 (6.09) & 6.22 (0.89) & 10.66 (1.47) & 21.14 (3.02)\\
\quad RRNet & 7.16 (4.67) & 7.38 (2.55) & 19.36 (5.83) & 7.15 (1.03) & 12.33 (2.60) & 23.04 (4.09)\\
\quad TARNet & 6.55 (3.34) & 8.47 (2.37) & 19.20 (5.00) & 8.26 (1.30) & 14.70 (2.97) & 27.51 (3.54)\\
\quad CFR & 7.91 (5.24) & 8.59 (3.13) & 21.23 (7.35) & 8.06 (1.18) & 14.60 (2.76) & 27.49 (3.91)\\
\bottomrule
\end{tabular}
\end{adjustbox}
\end{table}

\subsection{Experiment 2: Homogeneous peer effects}
\label{sec:interference}
Experiment~1 has network confounding but no interference.  To evaluate a
genuine peer effect, Experiment~2 uses a DGP following \citet{jiang2022netest}
on the complete BlogCatalog and Flickr graphs.

\paragraph{DGP.} Treatments are independent Bernoulli draws whose
propensities depend on own and neighbors' covariates, so the graph confounds
assignment while positivity holds.  The exposure $z_i$ is the share of
$i$'s neighbors who are treated, and the outcome is linear in own treatment
and exposure, $Y_i(a,z)=b_i+.5\bar b_i+a+z+.1\epsilon_i$, where $b_i$
depends on own covariates and $\bar b_i$ is its neighbor average.  Hence
$\tau_{D,i}\equiv1$ and $\tau_{S,i}(0;.7,.2)\equiv.5$: this is a
response-surface calibration benchmark under network confounding and
interference, not a heterogeneous-effect benchmark.  We use five realizations
per graph (seeds 0--4); Appendix~\ref{app:dgp-exp2} gives the full
specification.

\begin{figure}[ht!]
\centering
\includegraphics[width=0.9\linewidth]{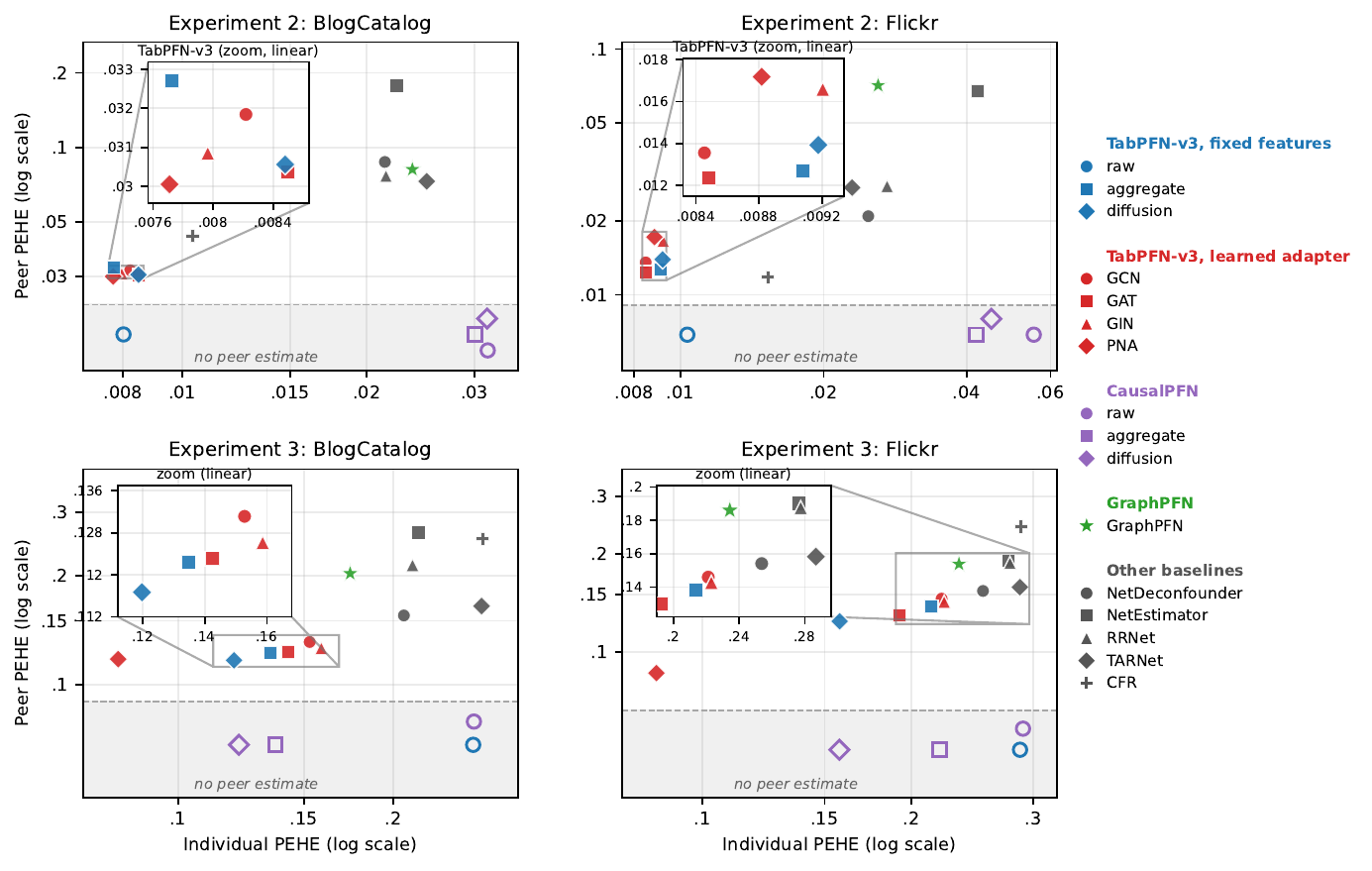}
\caption{Held-out PEHE in Experiment~2 (top) and Experiment~3 (bottom): mean
individual (horizontal) and peer (vertical) PEHE over five realizations, both
on log scales; lower-left is better.  Color marks the method family and shape
the individual method.  Insets enlarge crowded regions on linear axes.  Open
markers in the shaded band are methods with no peer estimate, placed by
individual PEHE only.  Exact values with sample SDs, including the 
Experiment~3 oracle ceiling, are in Appendix Tables~\ref{tab:peer-main}
and~\ref{tab:het-hard}.}
\label{fig:pehe-scatter}
\end{figure}

\paragraph{Results.}  Figure~\ref{fig:pehe-scatter} (top) shows a clear improvement
over the network-causal baselines on both graphs.  Every TabPFN-v3 variant
with an exposure input sits in the lower-left corner: its individual PEHE is
below that of every baseline, with CFR the closest and the other
network-causal baselines two to five times higher.  Its peer PEHE is also
lower than every baseline except CFR on Flickr, which is nominally best there
but not reliably so.  Within the TabPFN-v3 cluster, fixed graph features and
learned adapters differ by at most about .005, as expected when the outcome is
linear in a one-hop exposure and covariate aggregates already suffice.
Frozen CausalPFN is the weakest method for the individual effect, worse even
than raw TabPFN-v3, and GraphPFN is not competitive with the interference
baselines.  Appendix~\ref{app:exp2-more} gives the exact values and discusses
GraphPFN, the CFR comparison, and exposure support.

\subsection{Experiment 3: Nonlinear, dispersion-sensitive, multi-hop effects}
\label{sec:hard-heterogeneous}
Experiment~2 has constant effects, so it cannot show whether a learned graph
representation helps estimate heterogeneous ones.  Experiment~3 makes both
effects vary across nodes through graph structure that the fixed summaries
omit---nonlinear, dispersion-sensitive, and multi-hop functionals of the
covariates---and asks whether a learned message-passing adapter can recover
it.  It keeps the graphs, covariates, treatment assignment, exposure, split,
estimands, and seeds of Experiment~2 and changes only how the effects vary
across nodes.  Appendix~\ref{sec:heterogeneous} reports the complementary
case, in which the relevant structure is already a fixed one-hop summary.

\paragraph{DGP.} The outcome keeps the linear form of Experiment~2 but gives
each node its own slopes on own treatment and exposure.  Each slope combines
three graph functionals that one-hop covariate means do not capture: a
nonlinearity in own covariates, the dispersion of neighbors' covariates, and
a two-hop covariate mean (Appendix~\ref{app:dgp-exp3}).  A PNA encoder can
represent neighbor dispersion and multi-hop messages, whereas a fixed
neighbor mean cannot recover the dispersion term.

\paragraph{Results.}  Figure~\ref{fig:pehe-scatter} (bottom) shows that PNA
has the lowest individual PEHE on both graphs and the lowest peer PEHE on
Flickr, with paired improvements over fixed diffusion excluding zero in all
three cases; it ties diffusion for peer PEHE on BlogCatalog.  GCN, GAT, and
GIN trail diffusion throughout, consistent with PNA's minimum, maximum, and
standard-deviation aggregators capturing neighbor dispersion missed by fixed
features.  CausalPFN roughly matches the corresponding fixed-feature TabPFN
arms for individual effects but gives no peer estimate; GraphPFN and the
network-causal baselines remain far behind (individual PEHE .17--.29 versus
.08--.09 for PNA and .26--.29 for raw TabPFN).  An oracle using the DGP's
component features indicates substantial remaining headroom.
Appendix~\ref{app:exp3-full} gives exact values and paired intervals; the
appendix also reports PNA ablations, sensitivity to training context, label
budget, and treatment overlap, and replication on two further graphs.

\section{Real applications}
\label{sec:real-application}
We apply the estimators to a field experiment with real treatments and
outcomes.  No individual effect is observed, so we validate the estimates
against the randomized design.

\paragraph{Data and setup.}
\citet{paluck2016changing} randomized an anti-conflict program across New
Jersey middle schools.  In each of 28 treatment schools, an eligible pool of
students was split into blocks and exactly half of each block was invited;
the remaining students were never eligible.  We use these schools (11,932
students, 728 invited).  The graph is the union of wave-1 friendship
nominations (68,005 ties), treatment $A_i$ is invitation, the exposure $z_i$
is the share of $i$'s friends who were invited, and the 78 covariates are
pre-treatment survey, roster, and school characteristics.  The outcome is
whether a student wore the program's orange wristband at wave~2 (10,245
respondents).  The data are from ICPSR \citep{paluck2020icpsr}.

The design identifies each effect in a different group, so we fit each
outcome model only where the corresponding treatment was randomized.  The own
effect is identified among eligible students, invited with probability $1/2$
within blocks; the peer effect among never-eligible students, whose
probability of having an invited friend we compute by re-randomizing the
blocks. All predictions are out-of-fold from five-fold cross-fitting.

\paragraph{Evaluation.}
With known assignment probability $p$, the transformed outcome
$Y_i^*=Y_i(D_i-p)/\{p(1-p)\}$ is unbiased for the individual effect, where
$D_i$ is invitation for the own effect and having any invited friend for the 
peer effect.  The held-out mean of $(Y_i^*-\hat\tau_i)^2$ therefore equals PEHE
up to a constant shared by all methods \citep{athey2016recursive}.  We
report this $\tau$-risk for each method.

\begin{figure}[t]
\centering
\begin{minipage}[c]{.53\linewidth}
\centering\small
\captionof{table}{Paluck et al.\ wristband outcome: held-out $\tau$-risk
(lower is better), in parentheses the school-bootstrap SE of the difference
from a constant predictor at the design-based average.  Own effects are fitted on eligible and peer effects on
never-eligible students.}
\label{tab:paluck}
\resizebox{\linewidth}{!}{%
\begin{tabular}{lrr}
\toprule
Method & Own-effect $\tau$-risk & Peer-effect $\tau$-risk\\
\midrule
TabPFN-v3, diffusion & .9440 (.0015) & .8739 (.0013)\\
TabPFN-v3, PNA adapter & \textbf{.9423 (.0014)} & \textbf{.8731 (.0010)}\\
CausalPFN, diffusion & .9451 (.0010) & --\\
GraphPFN & .9425 (.0035) & .8740 (.0013)\\
NetDeconfounder & .9520 (.0036) & .8736 (.0012)\\
NetEstimator & .9548 (.0048) & .8739 (.0013)\\
RRNet & .9498 (.0026) & .8735 (.0012)\\
\bottomrule
\end{tabular}}
\end{minipage}\hfill
\begin{minipage}[c]{.43\linewidth}
\centering
\includegraphics[width=\linewidth]{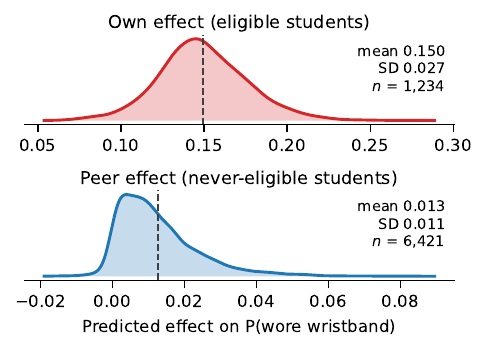}
\captionof{figure}{Densities of the PNA adapter's predicted effects
(dashed: means).}
\label{fig:paluck-effects}
\end{minipage}
\end{figure}

\paragraph{Findings.}
In Table~\ref{tab:paluck}, the PNA adapter has the lowest $\tau$-risk for
both own and peer effects.  TabPFN with diffusion features and GraphPFN are
close to it, while the network-causal baselines are worse.
 
Figure~\ref{fig:paluck-effects} shows what the adapter estimates.  The
predicted own effects are all positive and tightly concentrated: invitation
raises the probability of wearing the wristband by about 15 points for almost
every eligible student (90\% of predictions lie between .11 and .20), and the
predictions barely differ by gender, grade, teacher-rated influence, or
number of friends.  The program's direct effect thus appears large and nearly
homogeneous, and the remaining spread is too small to verify against the
design.  The predicted peer effects are much smaller, about one point on
average, and right-skewed: most never-eligible students are predicted to be
almost unaffected by their friends' invitations, while a minority are
predicted to respond more strongly.  Peer effects are smaller for students
with more friends (correlation $-.25$ with log degree), as expected when the
exposure is the share of friends invited, since one invited friend is a
smaller share of a larger friendship circle.
 
\section{Limitations and conclusion}
We estimate own- and peer-treatment effects under network interference with a
frozen tabular foundation model, and propose learning the graph
representation through the frozen decoder rather than prescribing it.  Graph
information is essential throughout.  A learned adapter gives the lowest
error under network confounding and, with a PNA encoder, when effects depend
on graph structure that fixed summaries omit; when a prescribed summary already captures the
relevant structure, as with homogeneous peer effects, it performs as well.  On
a randomized school network experiment, fitted where treatment was
randomized, the adapter recovers the experimental own effect and ranks first
among the methods compared.  The advantage is conditional: other message-passing
encoders do not share it, and with few labelled outcomes prescribed diffusion
features are preferable (Appendix~\ref{sec:label-budget}).

Our results have limitations.  Accurate factual prediction does not establish
the exchangeability and treatment--exposure support needed to read predicted
contrasts causally.  The simulations are transductive, use few realizations,
and test a small set of exposure mappings and response mechanisms; they do not
establish robustness to unseen graphs or other mechanisms.  In the field
experiment, the sample is too small to detect individual-level heterogeneity,
and all methods underestimate the peer effect.  Evaluation on new graphs,
richer exposure mappings, and further observational data would test how far
these findings extend.

\clearpage
\bibliography{refs}

\clearpage
\appendix 

\section{Statement}
\paragraph{AI use disclosure.}
We used GitHub Copilot, an AI coding and writing assistant in Visual Studio
Code, as a general-purpose tool. It helped implement and debug experiment
code, generate figures, edit and condense the manuscript text, check
consistency between the text and the code, and verify bibliographic entries
against official sources. The authors directed all research decisions and
checked all code, results, derivations, and text, and take full
responsibility for the content.

\paragraph{Code availability.}
Anonymized code for all experiments and the real-data application is
provided as supplementary material, including data-generating processes,
method implementations, baseline wrappers, run scripts with fixed seeds, and
figure scripts. The semi-synthetic benchmarks use publicly available graph
data: the BlogCatalog and Flickr releases of \citet{guo2020network}, and Cora
and Amazon-Computers. The school network
data are available from ICPSR \citep{paluck2020icpsr} under its terms of
use, which prohibit redistribution, so we provide only the code that
processes them.
 
\section{More numerical results}
\subsection{Collection of DGPs}
\label{app:dgps}
This section collects the full data-generating processes summarized in
Section~\ref{sec:experiments}.

\subsubsection{Experiment 1: network confounding without interference}
\label{app:dgp-exp1}
Experiment~1 uses the DGP of \citet{guo2020network}; we use their ten released
realizations per setting rather than regenerating it.  The graphs are the
BlogCatalog ($n=5{,}196$ nodes, $171{,}743$ undirected edges) and Flickr
($n=7{,}575$, $239{,}738$ edges) social networks, with no self-loops or
isolated nodes, and each node carries a bag-of-words vector $W_i$ (8,189 and
12,047 words, respectively).  A 50-topic latent Dirichlet allocation model
maps $W_i$ to a topic distribution $r_i\in\Delta^{49}$.  Each realization
draws a node uniformly at random and takes its topic distribution as the
treated centroid $r_1^c$; the control centroid is the mean topic distribution
$r_0^c=n^{-1}\sum_j r_j$.  With $G_{ij}\in\{0,1\}$ the unweighted adjacency,
\[
 p_{i1}=\kappa_1 r_i^\top r_1^c+\kappa\sum_{j\in N(i)} r_j^\top r_1^c,
 \qquad
 p_{i0}=\kappa_1 r_i^\top r_0^c+\kappa\sum_{j\in N(i)} r_j^\top r_0^c,
\]
\[
 A_i\sim\operatorname{Bernoulli}\!\left(
 \frac{e^{p_{i1}}}{e^{p_{i1}}+e^{p_{i0}}}\right),\qquad
 Y_i(0)=C\,p_{i0}+\varepsilon_i,\qquad
 Y_i(1)=C\,(p_{i0}+p_{i1})+\varepsilon_i,
\]
independently across nodes, with $\varepsilon_i\sim N(0,1)$ shared by the two
potential outcomes, $C=5$, $\kappa_1=10$, and $\kappa\in\{.5,1,2\}$ (Guo et
al.'s $\kappa_2$).  The observed outcome is
$Y_i=A_iY_i(1)+(1-A_i)Y_i(0)$.  Thus own and neighbors' topics confound
treatment and outcome, $\kappa$ sets the strength of the network part of the
confounding, and the effect $\tau_{D,i}=Y_i(1)-Y_i(0)=C\,p_{i1}$ is
noise-free and heterogeneous.  Neighbors' treatments do not enter $Y_i$, so
there is no interference.  The observed covariates $X_{100}$ are the columns
of $W$ in the union of each topic's most frequent words (top 100 per topic for
BlogCatalog and top 25 for Flickr), giving 2,160--2,221 and 1,205--1,206
columns across the released settings; the topic vectors $r_i$ themselves are
not released.  As a check on the released files, solving
$(\kappa_1 I+\kappa G)s=\boldsymbol{\tau}_D/C$, where $\boldsymbol{\tau}_D=(\tau_{D,i})_{i\in V}$, for $s_i=r_i^\top r_1^c$ with $C=5$
on representative realizations yields nonnegative values no larger than one, as required for an inner
product of two topic distributions, whereas $C=1$ would give values near
five.  The released effects average 6.67, 8.49,
and 20.55 on BlogCatalog and 4.37, 7.47, and 13.53 on Flickr for
$\kappa=.5,1,2$; Table~2 of \citet{guo2020network} reports these values with
the two datasets' rows interchanged.

\subsubsection{Experiment 2: homogeneous peer effects}
\label{app:dgp-exp2}
Experiment~2 generates five deterministic realizations per graph (seeds 0--4),
fit LDA with ten full-graph topics, and expose the full graph, covariates, and
factual treatments to every method while withholding test outcomes.

Let $c_i=\operatorname{sigmoid}(w_c^\top X_i)$ and
$b_i=\operatorname{sigmoid}(w^\top X_i)$, and let $\bar c_i$ and $\bar b_i$
denote one-hop neighbor averages.  Treatments are
graph-confounded, independent Bernoulli draws,
\[
\begin{aligned}
 e_i&=\operatorname{sigmoid}\big((c_i+\bar c_i)-\overline{(c+\bar c)}\big),\\
 A_i\mid X,G&\sim\mathrm{Bernoulli}(e_i)\quad\text{independently},\\
 z_i&=|N(i)|^{-1}\sum_{j\in N(i)}A_j,
\end{aligned}
\]
where $\overline{(c+\bar c)}$ is the realization's own empirical mean, a
data-driven intercept that keeps the average propensity near $.5$ instead of
drifting toward one tail of the sigmoid.  Because $0<e_i<1$ for every node,
this mechanism satisfies conditional treatment-level positivity; an earlier
deterministic-threshold version, $A_i=\mathbf 1\{\operatorname{sigmoid}(c_i+\bar
c_i)>\overline{\operatorname{sigmoid}(c+\bar c)}\}$, made $A_i$ a deterministic
function of $(X,G)$ and is retained in the codebase only to reproduce 
pre-revision results.  The response surface is
\[
 Y_i(a,z)=b_i+0.5\bar b_i+a+z+0.1\epsilon_i.
\]
Consequently $\tau_{D,i}\equiv1$ and $\tau_{S,i}(0;.7,.2)\equiv.5$.  We report held-out individual and
peer PEHE, together with absolute ATE error, over the same five seeded
realizations.  This is therefore a response-surface calibration benchmark
under network confounding and interference, not a heterogeneous-peer-effect
benchmark.

\subsubsection{Experiment 3: nonlinear, dispersion-sensitive, multi-hop effects}
\label{app:dgp-exp3}
Experiment~3 keeps the graphs, covariates, treatment assignment, exposure,
split, and seeds of Experiment~2 and makes both response-surface slopes
node-varying.  For each of the individual and spillover modifiers, we construct
\[
 \omega_i=.20\,\operatorname{std}\!\left[\tanh(2w_o^\top X_i)\right]
 +.28\,\operatorname{std}\!\left[\operatorname{sd}_{j\in N(i)}(w_d^\top X_j)\right]
 +.22\,\operatorname{std}\!\left[\overline{\overline{w_2^\top X}}_i\right].
\]
The first term is an own-covariate nonlinearity, the second is neighbor
dispersion, and the third is a two-hop mean.  We standardize the resulting
individual modifier to SD .33, residualize and re-standardize the independent
spillover modifier against it.  With $r_i$ and $\gamma_i$ the resulting
individual and spillover modifiers, the response surface is
\[
 Y_i(a,z)=b_i+.5\bar b_i+(1+r_i)a+(1+\gamma_i)z+.1\epsilon_i,
\]
so that $\tau_{D,i}=1+r_i$ and $\tau_{S,i}(0;.7,.2)=.5(1+\gamma_i)$.
Here the relevant use of ``does not commute'' is the elementary functional
sense: in general $P\tanh(Xw)\neq\tanh(PXw)$ for row-normalized adjacency
$P$, not a claim about an abstract non-commutative algebra.  Moreover,
neighbor dispersion is not determined by $PX$ at all.  Hence ordinary one-hop
means are no longer sufficient statistics. 

\subsection{More results on Experiment 1}
\label{app:exp1-more}
To separate the graph features from the predictor, we replace TabPFN-v3 by
ridge regression, HistGB, and XGBoost (settings in
Table~\ref{tab:config-baselines}) with identical inputs: the same SVD-100
covariates, fixed graph blocks, treatment, split, and S-learner queries.
Table~\ref{tab:input-matched} shows that only TabPFN benefits from the graph
blocks. Ridge barely changes across blocks, and both boosted-tree models do
best on raw features, whereas TabPFN-v3 improves sharply with aggregate or
aggsumlog features and then beats every conventional predictor in every
setting. The gain therefore comes from combining graph features with the
TabPFN predictor, not from the features alone.

\begin{table*}[ht!]
\centering\scriptsize
\caption{Experiment~1 with matched inputs: test PEHE, mean (sample SD) over
ten realizations. Rows differ only in the predictor and the fixed graph
block. Lower is better.}
\label{tab:input-matched}
\begin{adjustbox}{max width=\linewidth}
\begin{tabular}{llrrrrrr}
\toprule
Predictor & Features & BC .5 & BC 1 & BC 2 & Flickr .5 & Flickr 1 & Flickr 2\\
\midrule
TabPFN-v3 & raw & 5.82 (3.11) & 7.60 (2.32) & 17.92 (5.65) & 7.65 (1.19) & 13.82 (2.72) & 25.87 (3.61)\\
 & aggregate & 3.74 (1.68) & 4.61 (.92) & 8.61 (1.92) & 4.55 (.94) & 6.95 (.84) & 13.20 (1.80)\\
 & aggsumlog & \textbf{2.88 (1.28)} & \textbf{3.31 (.99)} & \textbf{5.24 (1.30)} & \textbf{4.30 (.95)} & \textbf{5.74 (.80)} & \textbf{9.75 (1.25)}\\
 & diffusion & 3.70 (1.64) & 4.59 (.95) & 8.62 (1.92) & 4.45 (.86) & 6.64 (.87) & 12.16 (1.17)\\
\midrule
Ridge & raw & 7.71 (4.99) & 8.19 (2.90) & 19.40 (6.66) & 7.93 (1.17) & 14.12 (2.88) & 26.54 (3.70)\\
 & aggregate & 7.66 (4.97) & 8.13 (2.85) & 19.17 (6.21) & 7.91 (1.16) & 14.07 (2.85) & 26.52 (3.75)\\
 & aggsumlog & 7.82 (5.34) & 7.89 (3.32) & 19.33 (7.29) & 7.78 (1.03) & 13.69 (2.66) & 25.73 (4.52)\\
 & diffusion & 7.66 (5.00) & 8.04 (2.92) & 18.99 (6.30) & 7.88 (1.11) & 13.89 (2.77) & 26.21 (4.16)\\
\midrule
HistGB & raw & 8.89 (5.53) & 9.14 (3.44) & 21.41 (7.01) & 8.64 (1.24) & 15.25 (3.47) & 28.47 (4.58)\\
 & aggregate & 9.20 (5.70) & 9.69 (4.04) & 23.53 (8.22) & 9.42 (1.83) & 16.61 (4.68) & 30.47 (6.60)\\
 & aggsumlog & 9.17 (5.40) & 9.96 (3.77) & 23.62 (6.74) & 9.27 (1.04) & 16.79 (3.13) & 31.82 (5.60)\\
 & diffusion & 9.29 (5.78) & 9.79 (4.18) & 23.56 (8.05) & 9.18 (1.75) & 16.06 (4.16) & 29.79 (6.13)\\
\midrule
XGBoost & raw & 8.71 (5.53) & 8.89 (3.06) & 20.64 (6.55) & 8.49 (1.16) & 15.05 (3.39) & 27.86 (4.53)\\
 & aggregate & 8.81 (5.52) & 9.06 (3.72) & 21.54 (7.31) & 9.02 (1.77) & 15.73 (4.23) & 28.33 (5.56)\\
 & aggsumlog & 9.00 (5.33) & 9.86 (3.78) & 23.30 (6.52) & 9.36 (.98) & 16.94 (3.06) & 32.38 (5.82)\\
 & diffusion & 8.78 (5.53) & 9.10 (3.68) & 21.55 (7.12) & 8.95 (1.70) & 15.77 (4.25) & 28.58 (5.68)\\
\bottomrule
\end{tabular}
\end{adjustbox}
\end{table*}

\subsection{More results on Experiment 2}
\label{app:exp2-more}
\begin{table}[t]
\centering\small
\caption{Experiment~2 held-out PEHE: mean (sample SD) over five full-graph 
realizations.  ``--'' denotes a method without a valid peer query (no
exposure input, or a CATE-only interface).  NetDeconfounder, TARNet, and CFR
are their released interference variants.  Bold identifies the lowest mean in
each column.}
\label{tab:peer-main}
\begin{adjustbox}{max width=\linewidth}
\begin{tabular}{lrrrr}
\toprule
& \multicolumn{2}{c}{BlogCatalog} & \multicolumn{2}{c}{Flickr}\\
\cmidrule(lr){2-3}\cmidrule(lr){4-5}
Method & Individual & Peer & Individual & Peer\\
\midrule
\multicolumn{5}{l}{\emph{TabPFN-v3, fixed graph features}}\\
\quad raw & .0080 (.0013) & -- & .0103 (.0007) & --\\
\quad aggregate & .0077 (.0005) & .0327 (.0054) & .0091 (.0017) & .0127 (.0023)\\
\quad diffusion & .0085 (.0009) & .0306 (.0058) & .0092 (.0013) & .0139 (.0021)\\
\midrule
\multicolumn{5}{l}{\emph{TabPFN-v3, learned graph adapter}}\\
\quad GCN & .0082 (.0009) & .0318 (.0074) & \textbf{.0085 (.0014)} & .0136 (.0024)\\
\quad GAT & .0085 (.0010) & .0304 (.0078) & .0085 (.0015) & .0123 (.0016)\\
\quad GIN & .0080 (.0011) & .0309 (.0050) & .0092 (.0016) & .0166 (.0029)\\
\quad PNA & \textbf{.0077 (.0011)} & \textbf{.0301 (.0087)} & .0088 (.0013) & .0172 (.0044)\\
\midrule
\multicolumn{5}{l}{\emph{CausalPFN, fixed graph features}}\\
\quad raw & .0315 (.0026) & -- & .0553 (.0024) & --\\
\quad aggregate & .0301 (.0040) & -- & .0419 (.0012) & --\\
\quad diffusion & .0314 (.0023) & -- & .0451 (.0024) & --\\
\midrule
GraphPFN & .0237 (.0013) & .0815 (.0170) & .0261 (.0020) & .0712 (.0062)\\
\midrule
\multicolumn{5}{l}{\emph{Other baselines}}\\
\quad NetDeconfounder & .0214 (.0044) & .0873 (.0504) & .0248 (.0061) & .0209 (.0091)\\
\quad NetEstimator & .0224 (.0054) & .1777 (.0371) & .0422 (.0066) & .0675 (.0224)\\
\quad RRNet & .0215 (.0047) & .0768 (.0186) & .0272 (.0045) & .0277 (.0094)\\
\quad TARNet & .0251 (.0012) & .0729 (.0160) & .0230 (.0018) & .0273 (.0079)\\
\quad CFR & .0104 (.0028) & .0438 (.0126) & .0153 (.0028) & \textbf{.0118 (.0073)}\\
\bottomrule
\end{tabular}
\end{adjustbox}
\end{table}

Table~\ref{tab:peer-main} gives the exact values behind
Figure~\ref{fig:pehe-scatter} (top).  Four points qualify the main-text
summary.

\paragraph{Learned adapters versus prescribed features.}  On BlogCatalog,
PNA has the lowest mean individual and peer PEHE, but no adapter differs
reliably from the aggregate or diffusion blocks: every paired five-seed
interval includes zero except one, where GAT is marginally worse than
aggregate for the individual effect.  On Flickr, the GCN and GAT adapters
reduce individual PEHE by a small but consistent margin (GCN's paired
intervals exclude zero against both blocks), and GAT has lower peer PEHE than
diffusion; PNA and GIN show no reliable gain and nominally higher peer error.
These differences are an order of magnitude smaller than the gap to the
network-causal baselines.  This is the expected pattern: Experiment~2's
outcome depends on one-hop covariate means and a linear exposure term, which
the aggregate block already supplies, so a learned representation has little
to add.  The adapter's advantage appears when the response depends on
structure the fixed blocks omit, as in Experiment~3.

\paragraph{GraphPFN.}  GraphPFN trails the TabPFN-v3 methods and most
network-causal baselines; its Flickr peer PEHE is the worst in the table.
Released graph in-context prediction, queried counterfactually, therefore does
not by itself yield a well-calibrated causal response surface.

\paragraph{CFR.}  CFR has the lowest mean Flickr peer PEHE, but its paired
difference from TabPFN-v3 with aggregate features is small and its five-seed
95\% interval, $[-.012,.011]$, includes zero; aggregate TabPFN also has the
lower peer ATE error.  Because the effects are homogeneous and additive, a
model that conditions on $z$ mainly needs to estimate one common exposure
slope, which a two-head MLP can do well.

\paragraph{Exposure support.}  The peer contrast $z=.2\to.7$ lies within the
observed exposure range in every realization except one BlogCatalog seed,
whose minimum exposure is .24.  However, $z=.2$ is at or below the fifth
percentile of observed exposures in every realization, so the peer estimates
partly extrapolate even though treatment positivity holds by construction.

\subsection{More results on Experiment 3}
\subsubsection{Resource usage report}
\label{sec:resource-profile}
Table~\ref{tab:resource-profile} compares the cost of the two reported
Experiment~3 paths on one NVIDIA H100 GPU (medians of three timed repetitions on
the seed-0 realization of each graph).  ``Query'' covers all four
counterfactual predictions, and ``task parameters'' counts only weights
updated on the target graph; the TabPFN weights are frozen in both paths. 

\begin{table*}[ht!]
\centering\small
\caption{Single-GPU resource profile for the reported Experiment~3
pipelines.  Times are median seconds after one excluded warm-up; memory is
peak allocated GPU MiB.  The PNA row uses 2,000 encoder updates plus 200
warm-start updates.  This profiles the proposed-path trade-off, not a
hardware-independent or budget-matched benchmark against all external methods.}
\label{tab:resource-profile}
\begin{adjustbox}{max width=\linewidth}
\begin{tabular}{llrrrrr}
\toprule
Graph & Pipeline & Fixed features & Fit / encoder train & Query & Peak GPU & Task parameters / updates\\
\midrule
BlogCatalog & Frozen diffusion + TabPFN & .03 s & 1.09 s & 5.30 s & 1,029 MiB & 0 / 0\\
& PNA + frozen TabPFN & .00 s & 305.05 s & 6.16 s & 2,299 MiB & 218,946 / 2,000 (+200 warm)\\
\midrule
Flickr & Frozen diffusion + TabPFN & .05 s & 1.06 s & 5.77 s & 1,103 MiB & 0 / 0\\
& PNA + frozen TabPFN & .00 s & 325.74 s & 6.48 s & 2,776 MiB & 218,946 / 2,000 (+200 warm)\\
\bottomrule
\end{tabular} 
\end{adjustbox}
\end{table*}

The two paths differ almost entirely in training cost.  Frozen diffusion
with TabPFN needs no gradient updates and is ready in about a second, whereas
the PNA adapter must train a small graph encoder for about five minutes and
roughly doubles peak GPU memory.  Prediction cost is similar for both, because
they share the same frozen TabPFN decoder.  Freezing the decoder therefore
avoids fine-tuning the foundation model, but the learned representation is not
free: its accuracy gains on dispersion-sensitive effects come at the price of
a per-task encoder fit. 

\subsubsection{Full results on Experiment 3}
\label{app:exp3-full}

\begin{figure*}[ht!]
\centering
\begin{adjustbox}{max width=\linewidth} 
\begin{tikzpicture}[x=1.0cm,y=8cm, every node/.style={font=\scriptsize},
  curve/.style={thick, blue!70!black, mark=*, mark size=1.5pt}]
  \begin{scope}[xshift=0cm]
    \foreach \y/\lab in {0/0,.1/.1,.2/.2,.3/.3}{
      \draw[gray!30] (0,\y) -- (5.4,\y);
      \draw (0,\y) -- (-.08,\y) node[left] {\lab};}
    \draw[->] (0,0) -- (5.6,0);
    \draw[->] (0,0) -- (0,.34);
    \node[rotate=90, anchor=south] at (-.55,.16) {individual PEHE};
    \draw[curve] plot coordinates {(0,.2588) (1,.1347) (2,.1384) (3,.1198) (4,.0825) (5,.0264)};
    \foreach \x/\lab in {0/raw,1/mean,2/degree,3/diffusion,4/PNA,5/oracle}{
      \draw (\x,0) -- (\x,-.008);
      \node[rotate=35, anchor=east] at (\x,-.012) {\lab};}
    \node[font=\small\bfseries] at (2.7,.37) {BlogCatalog};
  \end{scope}
  \begin{scope}[xshift=7.6cm]
    \foreach \y/\lab in {0/0,.1/.1,.2/.2,.3/.3}{
      \draw[gray!30] (0,\y) -- (5.4,\y);
      \draw (0,\y) -- (-.08,\y) node[left] {\lab};}
    \draw[->] (0,0) -- (5.6,0);
    \draw[->] (0,0) -- (0,.34);
    \node[rotate=90, anchor=south] at (-.55,.16) {individual PEHE};
    \draw[curve] plot coordinates {(0,.2869) (1,.2137) (2,.2164) (3,.1577) (4,.0859) (5,.0311)};
    \foreach \x/\lab in {0/raw,1/mean,2/degree,3/diffusion,4/PNA,5/oracle}{
      \draw (\x,0) -- (\x,-.008);
      \node[rotate=35, anchor=east] at (\x,-.012) {\lab};}
    \node[font=\small\bfseries] at (2.7,.37) {Flickr};
  \end{scope}
\end{tikzpicture}
\end{adjustbox}
\caption{Experiment~3 individual-PEHE representation diagnostic (means over
five realizations; lower is better).  ``Mean'' is the one-hop aggregate arm;
``degree'' is aggsumlog; and diffusion supplies one-, two-, and three-hop
means. The PNA adapter and oracle components
provide the learned and privileged reference points, respectively.}
\label{fig:representation-curve}
\end{figure*}
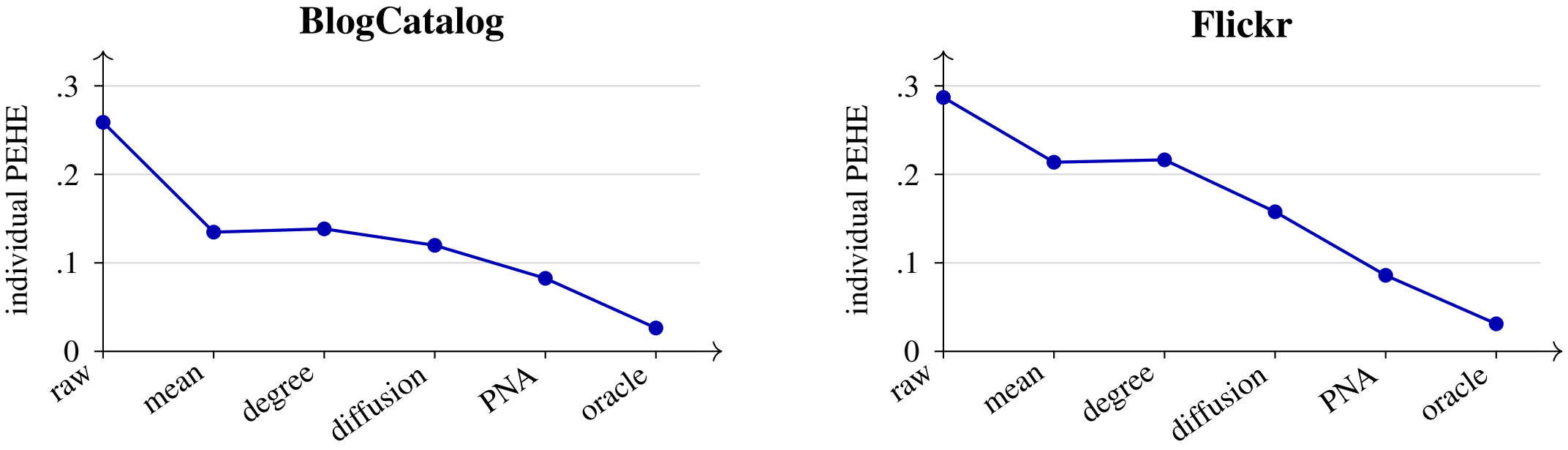

Table~\ref{tab:het-hard} gives the exact values behind
Figure~\ref{fig:pehe-scatter} (bottom), including an oracle that receives the
DGP's component features as a privileged ceiling.
Figure~\ref{fig:representation-curve} traces individual PEHE from raw
features through the prescribed blocks to the PNA adapter and the oracle.

\begin{table}[ht!]
\centering\small
\caption{Experiment~3 held-out PEHE: mean (sample SD) over five
realizations.  Oracle is a privileged DGP-feature ceiling, not an eligible
method.  ``--'' denotes a method without a valid peer query (no exposure
input, or a CATE-only interface).  NetDeconfounder, TARNet, and CFR are their
released interference variants.  Bold identifies the lowest mean among
eligible methods in each column.}
\label{tab:het-hard}
\begin{adjustbox}{max width=\linewidth}
\begin{tabular}{lrrrr}
\toprule
& \multicolumn{2}{c}{BlogCatalog} & \multicolumn{2}{c}{Flickr}\\
\cmidrule(lr){2-3}\cmidrule(lr){4-5}
Method & Individual & Peer & Individual & Peer\\
\midrule
Oracle ceiling & .0264 (.0021) & .0812 (.0170) & .0311 (.0028) & .0434 (.0066)\\
\midrule
\multicolumn{5}{l}{\emph{TabPFN-v3, fixed graph features}}\\
\quad raw & .2588 (.0130) & -- & .2869 (.0130) & --\\
\quad aggregate & .1347 (.0228) & .1224 (.0201) & .2137 (.0187) & .1381 (.0065)\\
\quad diffusion & .1198 (.0254) & \textbf{.1167 (.0181)} & .1577 (.0192) & .1244 (.0096)\\
\midrule
\multicolumn{5}{l}{\emph{TabPFN-v3, learned graph adapter}}\\
\quad GCN & .1528 (.0275) & .1311 (.0277) & .2212 (.0132) & .1459 (.0079)\\
\quad GAT & .1425 (.0239) & .1231 (.0159) & .1924 (.0144) & .1297 (.0060)\\
\quad GIN & .1586 (.0274) & .1261 (.0206) & .2231 (.0088) & .1427 (.0040)\\
\quad PNA & \textbf{.0825 (.0065)} & .1175 (.0153) & \textbf{.0859 (.0080)} & \textbf{.0864 (.0072)}\\
\midrule
\multicolumn{5}{l}{\emph{CausalPFN, fixed graph features}}\\
\quad raw & .2594 (.0126) & -- & .2898 (.0138) & --\\
\quad aggregate & .1369 (.0255) & -- & .2198 (.0243) & --\\
\quad diffusion & .1217 (.0258) & -- & .1576 (.0259) & --\\
\midrule
GraphPFN & .1741 (.0301) & .2031 (.0407) & .2343 (.0134) & .1861 (.0119)\\
\midrule
\multicolumn{5}{l}{\emph{Other baselines}}\\
\quad NetDeconfounder & .2070 (.0296) & .1553 (.0180) & .2538 (.0130) & .1540 (.0121)\\
\quad NetEstimator & .2171 (.0301) & .2637 (.0335) & .2765 (.0203) & .1903 (.0054)\\
\quad RRNet & .2129 (.0286) & .2143 (.0336) & .2775 (.0203) & .1876 (.0189)\\
\quad TARNet & .2659 (.0116) & .1649 (.0116) & .2868 (.0121) & .1582 (.0104)\\
\quad CFR & .2669 (.0240) & .2534 (.1572) & .2878 (.0136) & .2423 (.1678)\\
\bottomrule
\end{tabular}
\end{adjustbox}
\end{table}

\paragraph{Learned adapters versus prescribed features.}  The PNA adapter
has the lowest individual PEHE on both graphs and the lowest peer PEHE on
Flickr.  Against the best prescribed block, diffusion, its paired five-seed
intervals exclude zero in these three cases (individual: $[-.067,-.008]$ on
BlogCatalog and $[-.092,-.052]$ on Flickr; peer on Flickr: $[-.056,-.020]$).
For peer PEHE on BlogCatalog it ties diffusion ($[-.033,.034]$).  The GCN,
GAT, and GIN adapters trail diffusion in every column.  This is the pattern
the design predicts: the effects depend on neighbor dispersion and two-hop
structure that the prescribed blocks omit, and of the encoders only PNA, with
its minimum, maximum, and standard-deviation aggregators, can represent
dispersion directly.  The oracle shows that substantial headroom remains.

\paragraph{Representation diagnostic.}  In
Figure~\ref{fig:representation-curve}, individual PEHE falls from raw
features to the one-hop mean and diffusion blocks, falls further with the PNA
adapter, and is lowest for the oracle.  The degree-aware aggsumlog block does
no better than the mean, so degree information alone does not explain the
gain.  

\paragraph{Other methods.}  CausalPFN with the same blocks performs about as
well as the corresponding TabPFN arms for the individual effect but gives no
peer estimate.  GraphPFN and the network-causal baselines remain close to raw
TabPFN for the individual effect.  CFR's peer means are inflated by one failed
seed on each graph.  About 1\% of the simulated effect coefficients
are negative (up to 1.2\% on Flickr); these are retained without clipping.

\subsubsection{Ablation: which components matter in the PNA adapter? }
\label{sec:pna-ablation}
We ablate the PNA adapter in the Experiment~3 setting, with five seeds per
graph. The full configuration is the adapter used in the main text: factual
loss with MMD regularization, a 200-step diffusion-PCA warm start, a
24-dimensional representation, a 700-row training context, and 2,000 encoder
updates. During training, the decoder is a single-member TabPFN with
differentiable inputs and a 700-row context. After training, the reported
method freezes the representation and refits a standard TabPFN on all labelled
nodes. Each row of Table~\ref{tab:pna-ablation} changes one component and
keeps the PNA architecture and selection protocol fixed. The first part of a
row label says how the representation is learned (training); the second says what
predicts the effects from it (inference).

\begin{table*}[ht!]
\centering\small
\caption{Focused PNA ablation in Experiment~3: held-out PEHE, mean (sample
SD) over five Bernoulli-assignment realizations.  ``Full'' is MMD + warm start,
24 dimensions, and a 700-row training context.  All rows except the
MLP-decoder row learn PNA through the frozen differentiable TabPFN decoder.
``Refit TabPFN'' is a standard TabPFN fit on all labelled nodes using the
learned representation; ``training decoder'' reuses the single-member, 700-row
decoder from training. TabPFN weights are never updated.}
\label{tab:pna-ablation}
\begin{adjustbox}{max width=\linewidth}
\begin{tabular}{lrrrr}
\toprule
& \multicolumn{2}{c}{BlogCatalog} & \multicolumn{2}{c}{Flickr}\\
Representation learning / inference path & Individual & Peer & Individual & Peer\\
\midrule
Full / refit TabPFN & .075 (.016) & .114 (.010) & .087 (.008) & .087 (.007)\\
Full / training decoder (700-row context, no ensembling) & .090 (.012) & .140 (.011) & .100 (.009) & .118 (.013)\\
Full / HistGB & .136 (.023) & .199 (.024) & .135 (.011) & .138 (.015)\\
No MMD / refit TabPFN & .081 (.008) & .115 (.009) & .085 (.005) & .079 (.002)\\
No warm start / refit TabPFN & .086 (.017) & .119 (.012) & .095 (.006) & .087 (.007)\\
6-dimensional representation / refit TabPFN & .081 (.010) & .106 (.014) & .099 (.011) & .080 (.007)\\
128-row training context / refit TabPFN & .062 (.009) & .110 (.011) & .079 (.006) & .097 (.013)\\
MLP decoder / refit TabPFN & .206 (.021) & .162 (.024) & .251 (.019) & .159 (.009)\\
\bottomrule
\end{tabular}
\end{adjustbox}
\end{table*} 
 
\paragraph{The decoder matters at both training and inference stages.} Learning the representation
through an MLP decoder instead of the frozen TabPFN decoder roughly triples
individual PEHE and also worsens peer PEHE on both graphs, even though the
final predictions still come from refit TabPFN. A PNA embedding alone
therefore does not explain the gain; the decoder used to train it does.
Likewise, replacing the refit TabPFN with HistGB on the same learned
representation worsens both estimands. For both comparisons, the paired 95\%
intervals exclude zero for each graph and estimand.

\paragraph{Refitting TabPFN after training helps.} Predicting effects with
the training decoder, which has one ensemble member and a 700-row context, is
worse than refitting standard TabPFN on all labelled nodes, for both
estimands on both graphs.

\paragraph{The remaining components are secondary.} Removing MMD or the warm
start, reducing the representation to six dimensions, or shrinking the training
context to 128 rows changes PEHE by at most about .013, in either direction. Only two
of these individual-PEHE changes are distinguishable from zero: removing the
warm start hurts on BlogCatalog, and the six-dimensional representation hurts
on Flickr. The gains of the adapter thus come from the encoder--decoder
construction, not from MMD, a large context, or a large representation.

\subsubsection{Test: how sensitive is performance to training-context size? }
\label{sec:context-size}
We retrain the PNA adapter in Experiment~3 with training contexts of 128,
256, 512, 700, and 1,000 rows, keeping everything else fixed: the encoder, the
2,000 updates, the 256-row query batch, and the refit TabPFN on all labelled
nodes used for the final estimates. Only the context of the training decoder
changes. 


\begin{figure*}[t]
\centering
\includegraphics[width=.82\textwidth]{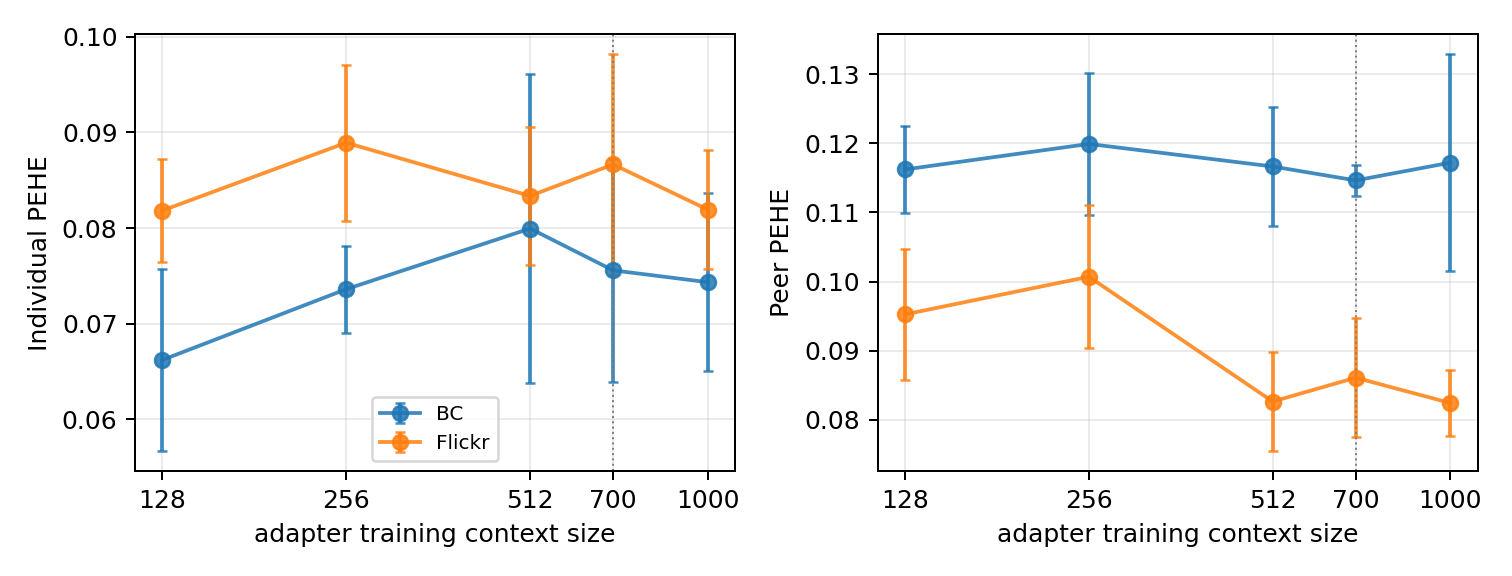}
\caption{PNA PEHE versus training-decoder context size in
Experiment~3.  Points are five-seed means and error bars are sample SDs; the dotted
line marks the 700-row default.}
\label{fig:context-size}
\end{figure*}

PEHE is flat across the sweep for both estimands on both graphs
(Figure~\ref{fig:context-size}), and larger contexts do not help. Against the
700-row default, the only paired 95\% interval that excludes zero is
BlogCatalog individual PEHE at 128 rows, which is slightly better. A small
training context therefore suffices.
 
\subsubsection{Decoder context at prediction time: all rows versus sampled subsets}
\label{sec:context-resampling}  
After training, the reported method refits TabPFN with all labelled nodes as
context, so the final predictions involve no random choice of context rows.
We test whether sampled contexts would do as well. For each Experiment~3
realization we train the PNA encoder once and freeze it, then decode with
TabPFN models that each condition on an independent random 700-row subset of
the labelled nodes, averaging the predictions of $K\in\{1,3,5\}$ such models.
Only the decoding context varies.

\begin{table*}[ht!] 
\centering\small
\caption{Decoder context at prediction time, with the PNA encoder frozen:
held-out PEHE in Experiment~3, mean (sample SD) over five realizations.
``All fit'' decodes with every labelled node, as in all reported
results.  ``$K$ sampled'' averages the predictions of $K$ decoders, each
conditioned on an independent random 700-row labelled subset.  ``ctx. SD''
is the within-realization SD of PEHE across those subsets, averaged over
realizations (Individual/Peer); it is undefined for $K=1$.}
\label{tab:context-resampling}
\begin{adjustbox}{max width=\linewidth}
\begin{tabular}{lrrrrrr}
\toprule
& \multicolumn{3}{c}{BlogCatalog} & \multicolumn{3}{c}{Flickr}\\
Decoding context & Individual & Peer & ctx. SD (I/P) & Individual & Peer & ctx. SD (I/P)\\
\midrule
All fit (deterministic) & \textbf{.072 (.006)} & \textbf{.111 (.014)} & -- & \textbf{.087 (.004)} & \textbf{.087 (.005)} & --\\
$K=1$ sampled & .084 (.004) & .144 (.022) & -- & .102 (.005) & .123 (.018) & --\\
$K=3$ sampled & .077 (.004) & .145 (.014) & .002/.012 & .094 (.003) & .120 (.015) & .003/.005\\
$K=5$ sampled & .076 (.004) & .149 (.012) & .003/.014 & .093 (.003) & .114 (.012) & .004/.008\\
\bottomrule
\end{tabular}
\end{adjustbox}
\end{table*}

Decoding with all labelled nodes is best for both estimands on both graphs;
every sampled configuration has higher PEHE, with all paired 95\% intervals
excluding zero (Table~\ref{tab:context-resampling}). Averaging three or five
subsets narrows the gap for the individual effect but not for the peer
effect. Which subset is drawn matters little, though peer predictions are
more sensitive to it than individual ones.

\subsubsection{Test: whether the number of observed outcome-labels matters}
\label{sec:label-budget}
In many network applications the graph, covariates, and treatments are
observed for every node, but outcomes are costly to collect. Fixed graph
features with frozen TabPFN have nothing to train, whereas the PNA adapter
must learn its encoder from the labelled nodes. We therefore repeat
Experiment~3 with outcomes observed for only 5, 10, 20, 40, or 80\% of nodes
(260--4,157 on BlogCatalog, 379--6,060 on Flickr). Within a realization, the
labelled sets are nested, treatment-stratified subsets of the 80\% fit pool;
everything else, including the 20\% test nodes, is fixed. We compare four
methods, each using only the labelled nodes: \textbf{Diffusion} (frozen
TabPFN on the one- to three-hop diffusion block); \textbf{PNA} (the adapter,
retrained at each budget); and \textbf{Ridge} and \textbf{HistGB}
S-learners on the same inputs as Diffusion, which isolate the contribution
of the TabPFN predictor.

\begin{figure*}[ht!]
\centering
\includegraphics[width=.94\textwidth]{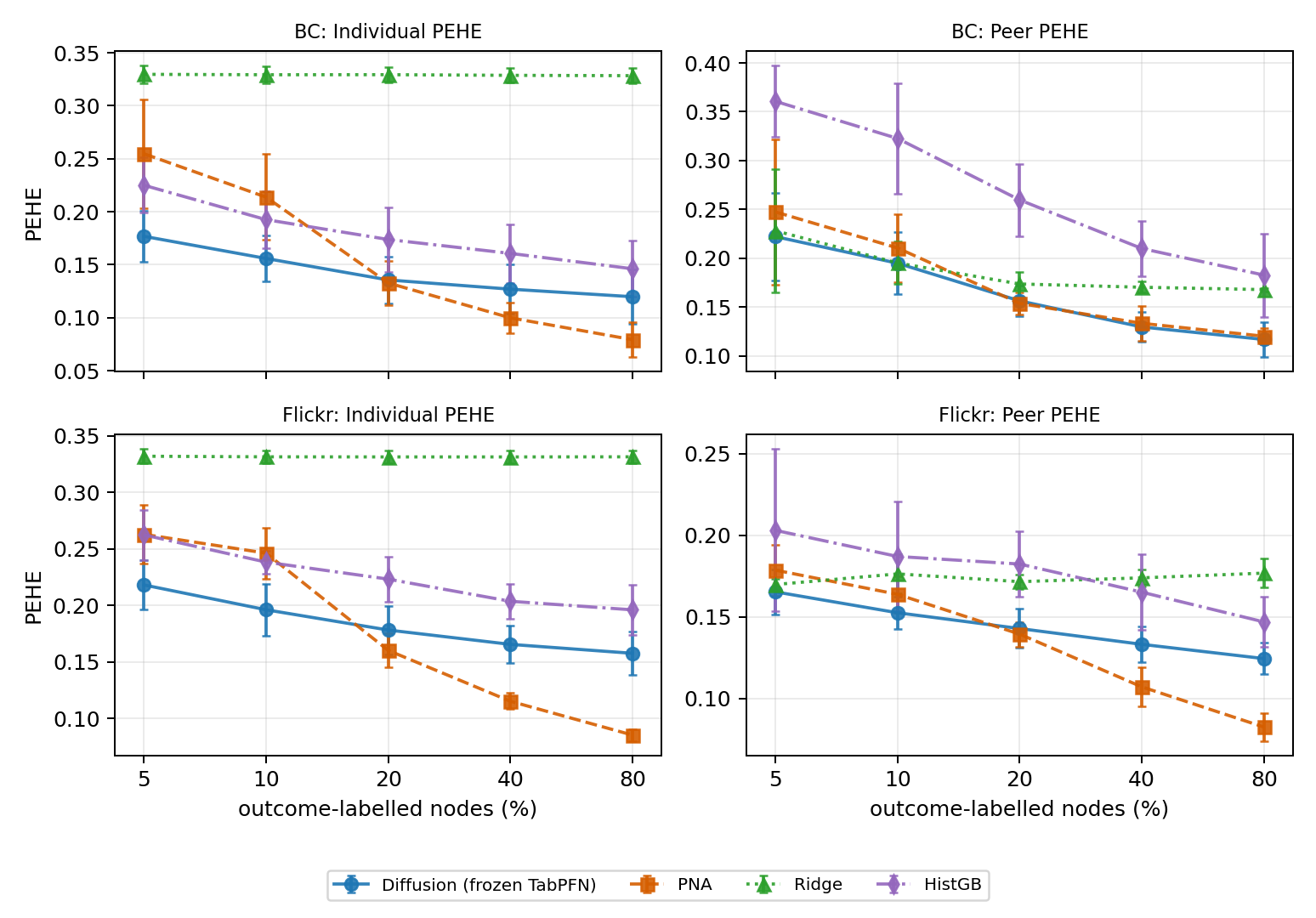}
\caption{Experiment~3 label-budget sweep.  Error bars are sample SDs
over five realizations; each method receives the same nested factual-label
sets.}
\label{fig:label-budget}
\end{figure*} 

\paragraph{Fixed features win with few labels; the adapter wins with more.}
At 5 and 10\% labels, Diffusion has the lowest individual PEHE on both
graphs, because the adapter has too few labelled nodes to fit its encoder
(Figure~\ref{fig:label-budget}). The two are comparable at 20\%, and from
40\% onward PNA is clearly best on both graphs. Peer PEHE shows the same
crossover on Flickr; on BlogCatalog, Diffusion and PNA remain comparable
from 20\% onward.

\paragraph{TabPFN beats conventional predictors on the same features.}
Diffusion has lower individual PEHE than HistGB at every budget on both
graphs. Ridge does not improve with more labels, since a linear model cannot
fit this nonlinear DGP.

In practice, fixed diffusion features with frozen TabPFN are the better
choice when outcome labels are very scarce; once enough labels are available,
the PNA adapter captures graph structure that fixed summaries miss, such as
neighbor dispersion.

\subsubsection{Test: Conditional treatment overlap}
\label{sec:overlap}
We vary treatment overlap within the Experiment~3 DGP by changing only the
temperature $T$ of the graph-confounded treatment logit,
$e_i=\operatorname{sigmoid}(\ell_i/T)$, over $T\in\{1,.1,.05,.02\}$ with five
seeds. The graph, covariates, outcome surface, true effects, and train/test
split are fixed within a seed; treatments are drawn from a separate random
stream. We summarize overlap by $o=\overline{\min\{e_i,1-e_i\}}$, computed
from the true propensities. It falls about five-fold from $T=1$ to $T=.02$,
where 71\% of nodes have propensity outside $[.1,.9]$.

\begin{figure*}[ht!]
\centering
\includegraphics[width=.94\textwidth]{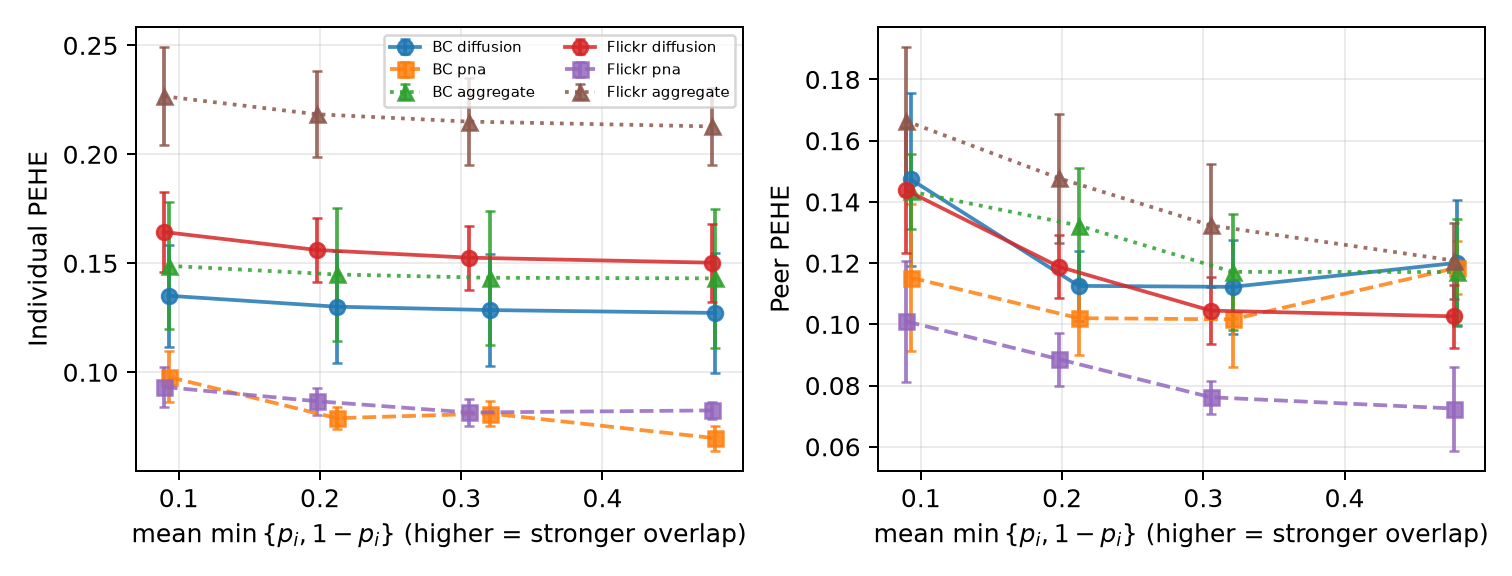}
\caption{PEHE versus the DGP conditional-treatment-overlap score in
Table~\ref{tab:overlap}.  Points are regime means and error bars are sample
SDs over five seeds.}
\label{fig:overlap}
\end{figure*}

PEHE generally rises as overlap falls (Table~\ref{tab:overlap},
Figure~\ref{fig:overlap}). For the fixed-feature arms, peer PEHE rises more
than individual PEHE, since the peer contrast queries the tails of the
exposure distribution. PNA degrades gradually and has the lowest PEHE in
every regime on both graphs, except for peer PEHE on BlogCatalog at $T=1$,
where the aggregate arm is marginally lower.

\begin{table*}[ht!]
\centering\scriptsize
\caption{Experiment~3 conditional-treatment-overlap sensitivity: held-out
PEHE, mean (sample SD) over five seeds.  $o=\overline{\min\{e_i,1-e_i\}}$ is
the DGP conditional-overlap score; only treatment assignment changes across
regimes.  I/P denote individual/peer PEHE.}
\label{tab:overlap}
\begin{adjustbox}{max width=\linewidth}
\begin{tabular}{llrrrrrrr}
\toprule
Graph & Regime & $o$ & Agg. I & Agg. P & Diff. I & Diff. P & PNA I & PNA P\\
\midrule
BlogCatalog & strong ($T=1$) & .480 & .143 (.032) & \textbf{.117 (.017)} & .127 (.028) & .120 (.021) & \textbf{.070 (.006)} & .119 (.009)\\
& moderate ($T=.1$) & .321 & .143 (.031) & .117 (.019) & .129 (.026) & .112 (.015) & \textbf{.081 (.006)} & \textbf{.102 (.016)}\\
& weak ($T=.05$) & .212 & .145 (.031) & .132 (.019) & .130 (.026) & .113 (.011) & \textbf{.079 (.005)} & \textbf{.102 (.012)}\\
& very weak ($T=.02$) & .093 & .149 (.029) & .143 (.012) & .135 (.023) & .147 (.028) & \textbf{.098 (.012)} & \textbf{.115 (.024)}\\
\midrule
Flickr & strong ($T=1$) & .478 & .213 (.018) & .121 (.012) & .150 (.018) & .103 (.010) & \textbf{.082 (.004)} & \textbf{.073 (.014)}\\
& moderate ($T=.1$) & .305 & .215 (.020) & .132 (.020) & .153 (.015) & .104 (.011) & \textbf{.082 (.006)} & \textbf{.076 (.005)}\\
& weak ($T=.05$) & .198 & .218 (.020) & .148 (.021) & .156 (.015) & .119 (.010) & \textbf{.087 (.006)} & \textbf{.089 (.009)}\\
& very weak ($T=.02$) & .089 & .227 (.023) & .166 (.024) & .164 (.018) & .144 (.021) & \textbf{.093 (.009)} & \textbf{.101 (.020)}\\
\bottomrule
\end{tabular}
\end{adjustbox}
\end{table*}

\subsubsection{Test: whether the performance generalizes to more networks? }
\label{sec:breadth}
We repeat Experiment~3 on two further graphs, Cora (citation) and
Amazon-Computers (co-purchase), with the same DGP, five seeds, and 80/20
split as on BlogCatalog and Flickr. The four graphs differ substantially in
size, density, degree tail, and feature assortativity
(Table~\ref{tab:breadth-stats}). Assortativity gap is the mean cosine
similarity of edge endpoints' features minus that of random node pairs.
Covariates are reduced to ten components on every graph, so the comparison
varies graph structure, not raw feature dimension.

\begin{table}[ht!]
\centering\small
\caption{Source-graph variation in the cross-graph Experiment~3 diagnostic.  $d_{.95}$
is the 95th percentile of degree; $p_{\rm raw}$ is source feature width before
the common ten-component DGP reduction.}
\label{tab:breadth-stats}
\begin{adjustbox}{max width=\linewidth}
\begin{tabular}{llrrrrr}
\toprule
Graph & Domain & Nodes & Density & $d_{.95}$ & $p_{\rm raw}$ & Assort. gap\\
\midrule
Cora & citation & 2,708 & .0014 & 9 & 1,433 & .112\\
BlogCatalog & social & 5,196 & .0127 & 169 & 8,189 & .007\\
Flickr & social & 7,575 & .0084 & 247 & 12,047 & .001\\
Amazon-Computers & co-purchase & 13,752 & .0026 & 101 & 767 & .148\\
\bottomrule
\end{tabular}
\end{adjustbox}
\end{table}

\begin{table*}[ht!]
\centering\small
\caption{Cross-graph Experiment~3 PEHE: mean (sample SD) over five 
realizations.  Fixed is the best eligible fixed-summary arm (diffusion in all
eight columns); oracle is a privileged DGP-feature ceiling.  Lower is better.}
\label{tab:breadth-pehe}
\begin{adjustbox}{max width=\linewidth}
\begin{tabular}{lrrrrrrr}
\toprule
& \multicolumn{4}{c}{Individual PEHE} & \multicolumn{3}{c}{Peer PEHE}\\
Graph & Raw & Fixed & PNA & Oracle & Fixed & PNA & Oracle\\
\midrule
Cora & .268 (.009) & .189 (.005) & \textbf{.151 (.011)} & .051 (.004) & .124 (.003) & \textbf{.104 (.008)} & .048 (.006)\\
BlogCatalog & .259 (.013) & .120 (.025) & \textbf{.082 (.007)} & .026 (.002) & \textbf{.117 (.018)} & .117 (.015) & .081 (.017)\\
Flickr & .287 (.013) & .158 (.019) & \textbf{.086 (.008)} & .031 (.003) & .124 (.010) & \textbf{.086 (.007)} & .043 (.007)\\
Amazon-Computers & .226 (.026) & .136 (.010) & \textbf{.083 (.015)} & .035 (.003) & .157 (.009) & \textbf{.083 (.010)} & .051 (.005)\\
\bottomrule
\end{tabular}
\end{adjustbox}
\end{table*}

The Experiment~3 pattern holds on all four graphs
(Table~\ref{tab:breadth-pehe}). PNA improves individual PEHE over the best
fixed-summary arm on every graph, and every paired 95\% interval excludes
zero. For peer PEHE it improves on Cora, Flickr, and Amazon-Computers and
ties on BlogCatalog. The oracle remains well ahead on every graph, leaving
room for better representations.

\subsection{Experiment 4: when we know the form of heterogeneous effects}
\label{sec:heterogeneous}

Experiment~4 is the counterpart of Experiment~3. There, effect heterogeneity
depends on graph structure that fixed summaries omit. Here, it depends only
on own covariates and the one-hop neighbor mean, which the aggregate features
supply directly. The question is whether a learned adapter still helps when
the fixed features already contain the relevant statistic.

The graph, covariates, network-confounded treatment, exposure, and 80/20
split are those of Experiment~2; only the response surface changes, making
both slopes node-varying. With independent weights, define standardized own
and neighbor-mean scores
\[
 r_i^{\rm own}=\operatorname{std}(w_{\rm own}^\top X_i),\quad
 r_i^{\rm nbr}=\operatorname{std}\left(\overline{w_{\rm nbr}^\top X}_i\right),
\]
analogous scores $s_i^{\rm own},s_i^{\rm nbr}$, and
\[
 r_i=.25r_i^{\rm own}+.25r_i^{\rm nbr},\qquad
 s_i=.25s_i^{\rm own}+.25s_i^{\rm nbr},\qquad
 \gamma_i=s_i-\frac{r^\top s}{r^\top r}r_i,
\]
so that the own and spillover modifiers are orthogonal. The response surface
is
\[
 Y_i(a,z)=b_i+.5\bar b_i+(1+r_i)a+(1+\gamma_i)z+.1\epsilon_i,
\]
giving $\tau_{D,i}=1+r_i$ and $\tau_{S,i}(0;.7,.2)=.5(1+\gamma_i)$. The
coefficients $1+r_i$ and $1+\gamma_i$ have standard deviations of about
.3--.4 across nodes, so PEHE here measures recovery of genuine heterogeneity.

\begin{table}[ht!]
\centering\small
\caption{Experiment~4 held-out PEHE: mean (sample SD) over five
realizations.  ``--'' denotes a method without a valid peer query (no
exposure input, or a CATE-only interface).  NetDeconfounder, TARNet, and CFR
are their released interference variants.  Bold identifies the lowest mean in
each column.}
\label{tab:het-mean}
\begin{adjustbox}{max width=\linewidth}
\begin{tabular}{lrrrr}
\toprule
& \multicolumn{2}{c}{BlogCatalog} & \multicolumn{2}{c}{Flickr}\\
\cmidrule(lr){2-3}\cmidrule(lr){4-5}
Method & Individual & Peer & Individual & Peer\\
\midrule
\multicolumn{5}{l}{\emph{TabPFN-v3, fixed graph features}}\\
\quad raw & .2221 (.0093) & -- & .2504 (.0075) & --\\
\quad aggregate & .0383 (.0042) & \textbf{.0967 (.0059)} & .0578 (.0012) & \textbf{.0576 (.0067)}\\
\quad diffusion & .0440 (.0036) & .1056 (.0100) & .0666 (.0012) & .0663 (.0055)\\
\midrule
\multicolumn{5}{l}{\emph{TabPFN-v3, learned graph adapter}}\\
\quad GCN & .1357 (.0082) & .1158 (.0058) & .2118 (.0139) & .1328 (.0093)\\
\quad GAT & .1342 (.0106) & .1120 (.0044) & .1798 (.0062) & .1123 (.0086)\\
\quad GIN & .1574 (.0286) & .1163 (.0110) & .2433 (.0121) & .1397 (.0112)\\
\quad PNA & .1146 (.0135) & .1125 (.0100) & .1140 (.0154) & .0998 (.0101)\\
\midrule
\multicolumn{5}{l}{\emph{CausalPFN, fixed graph features}}\\
\quad raw & .2222 (.0090) & -- & .2493 (.0074) & --\\
\quad aggregate & \textbf{.0293 (.0032)} & -- & \textbf{.0348 (.0020)} & --\\
\quad diffusion & .0353 (.0027) & -- & .0397 (.0027) & --\\
\midrule
GraphPFN & .1368 (.0147) & .1758 (.0124) & .2012 (.0164) & .1725 (.0167)\\
\midrule
\multicolumn{5}{l}{\emph{Other baselines}}\\
\quad NetDeconfounder & .2333 (.0122) & .1569 (.0101) & .2856 (.0137) & .1512 (.0106)\\
\quad NetEstimator & .2335 (.0098) & .2425 (.0351) & .2655 (.0096) & .1790 (.0130)\\
\quad RRNet & .2328 (.0088) & .2023 (.0235) & .2650 (.0101) & .1737 (.0072)\\
\quad TARNet & .2262 (.0056) & .2397 (.1643) & .2507 (.0066) & .1461 (.0164)\\
\quad CFR & .2236 (.0072) & .1771 (.0076) & .2514 (.0075) & .1587 (.0094)\\
\bottomrule
\end{tabular}
\end{adjustbox}
\end{table}

Fixed aggregation is best in this case, as expected (Table~\ref{tab:het-mean}). CausalPFN on aggregate
features has the lowest individual PEHE, and frozen TabPFN on aggregate
features the lowest peer PEHE, on both graphs. No learned adapter improves
on them; PNA is the best adapter, and GCN, GAT, and GIN are well behind.
Graph information is still essential: raw TabPFN and the network-causal
baselines have several times the individual PEHE of the aggregate arms.
Together with Experiment~3, this shows that the adapter pays off when the
fixed summaries miss the relevant graph statistic, and not when they
already contain it.  

\section{When the exposure mapping is unknown}
\label{sec:unknown-exposure}
\subsection{Method}
Every estimator in the main text receives a prescribed scalar exposure. The
adapter extends to an unknown exposure mapping by also learning a representation $h_i^A$
of the neighbors' treatments and use rows $[X_i,h_i^X,A_i,h_i^A]$; no
prescribed exposure enters the estimator.  The treatment encoder is a one-hop
set encoder.  Each node $j$ sends a message
$m_j=\psi_\eta\bigl(A_j,\log(1+d_j)\bigr)$ from a shared two-layer network.
The encoder pools these messages over $M(i)$, either $N(i)$
(\emph{neighbors-only}) or $\oN(i)$ (\emph{self-inclusive}), through their
mean $\bar m_i=c_i^{-1}\sum_{j\in M(i)}m_j$, scaled sum, and coordinatewise
variance, where $c_i=|M(i)|$:
\[
 h_i^A=\operatorname{LN}\Bigl(\rho_\eta\bigl[\bar m_i,\;c_i^{-1/2}\textstyle\sum_{j\in M(i)}m_j,\;
 c_i^{-1}\textstyle\sum_{j\in M(i)}m_j^2-\bar m_i^2,\;\log(1+c_i)\bigr]\Bigr)
\]
with a two-layer readout $\rho_\eta$.  Messages are computed before any pooling
and there is a single readout, so in the neighbors-only version $h_i^A$ does
not depend on $A_i$ or on any non-neighbor's treatment, even on graphs with
cycles.  The covariate encoder is a normalized GCN or the PNA encoder of
Section~\ref{sec:adapters}.  Both encoders are trained jointly through the
frozen decoder with the factual loss; the MMD penalty applies only to $h^X$.

Queries recompute $h^A$ at each counterfactual assignment, with the selected
encoders and the final decoder's context held fixed.  The own effect changes
only $A_i$ and keeps all neighbors' assignments factual.  For the peer effect
$\tau_{S,i}(0;p_1,p_0)$, we hold $A_i=0$, draw each neighbor's treatment
independently under $\pi_{p_0}$ or $\pi_{p_1}$ (assignments outside $N(i)$
stay factual, which is equivalent under neighborhood interference), and
average the decoder's predictions over the draws.  This is a Monte Carlo
version of the policy average in \eqref{eq:id-exposure} with the learned
representation in place of a known exposure.  Isolated nodes have no
neighbors to reassign, so their peer effect is zero and they are excluded from
peer-effect scoring.

\subsection{Evaluation setup}
We evaluate both treatment branches, self-inclusive and neighbors-only, on
Experiments~1--4 and the cross-graph diagnostic, with the same splits and
realization seeds as the known-exposure runs. The covariate encoder is a GCN
throughout; on Experiment~3 and the cross-graph diagnostic we also use the
PNA encoder of the known-exposure adapter. Experiments~1, 2, and~4 use 200
encoder updates and a six-dimensional covariate representation;
Experiment~3 and the cross-graph diagnostic use 2,000 updates, a
24-dimensional covariate representation, and wider encoders. The treatment
representation is six-dimensional, and the checkpoint with the lowest
validation loss is selected. Peer effects average predictions over 32
paired Bernoulli allocations per policy. The decoder is TabPFN-v3. 

\subsection{Self-inclusive versus neighbors-only}
Including the focal node's own message makes no consistent difference.
Across the paired self-minus-neighbors contrasts, nearly all intervals
include zero; the few that exclude it point in both directions and are
below .006 in magnitude.
Tables~\ref{tab:unknown-exp1} report the results.

\begin{table*}[ht!]
\centering\small
\caption{Experiment~1 test PEHE of the unknown-exposure adapters with the
TabPFN-v3 decoder: mean (sample SD) over ten realizations.  There is no interference in this
experiment, so only individual effects are evaluated.  Lower is better.
Compare Table~\ref{tab:pehe-exp1}.}
\label{tab:unknown-exp1}
\begin{adjustbox}{max width=\linewidth}
\begin{tabular}{lrrrrrr}
\toprule
Treatment representation & BC .5 & BC 1 & BC 2 & Flickr .5 & Flickr 1 & Flickr 2\\
\midrule
Self-inclusive & 2.93 (1.47) & 3.24 (.95) & 5.44 (1.56) & 3.71 (.78) & 4.89 (.71) & 8.79 (1.31)\\
Neighbors-only & 2.89 (1.37) & 3.26 (.95) & 5.44 (1.59) & 3.67 (.81) & 4.92 (.73) & 8.97 (1.73)\\
\bottomrule
\end{tabular}
\end{adjustbox}
\end{table*}

\subsection{The covariate encoder matters most}
Replacing the GCN covariate encoder with PNA lowers individual PEHE in every
paired realization of Experiment~3 and the cross-graph diagnostic, with all
paired intervals excluding zero (Table~\ref{tab:unknown-main}). Peer PEHE
also falls on Flickr, Cora, and Amazon-Computers, and is unchanged on
BlogCatalog. These gains are much larger than any difference between the
two treatment branches.
Tables~\ref{tab:unknown-main} report the results; intervals are paired $t$
intervals across realizations.
 
\begin{table*}[ht!]
\centering\small
\caption{Unknown-exposure adapters: held-out PEHE, mean (sample SD) over five
realizations with the TabPFN-v3 decoder, by
covariate encoder $h^X$ (normalized GCN, or the PNA encoder of the
known-exposure adapter; PNA is run on Experiment~3 and the cross-graph
diagnostic only).  ``Self'' is the
self-inclusive and ``Nbrs.'' the neighbors-only treatment branch.  Peer PEHE includes
Monte Carlo integration error from 32 allocations.  Amazon-Computers peer
PEHE excludes evaluated isolates.  Lower is better.}
\label{tab:unknown-main}
\begin{adjustbox}{max width=\linewidth}
\begin{tabular}{lllrrrr}
\toprule
& & & \multicolumn{2}{c}{Individual PEHE} & \multicolumn{2}{c}{Peer PEHE}\\
Setting & Graph & $h^X$ & Self & Nbrs. & Self & Nbrs.\\
\midrule
Exp.~2 & BlogCatalog & GCN & .0103 (.0010) & .0087 (.0013) & .0439 (.0133) & .0424 (.0137)\\
 & Flickr & GCN & .0116 (.0016) & .0089 (.0019) & .0383 (.0079) & .0420 (.0076)\\
\midrule
Exp.~3 & BlogCatalog & GCN & .1496 (.0271) & .1489 (.0264) & .1256 (.0173) & .1273 (.0221)\\
 &  & PNA & .1006 (.0102) & .1059 (.0101) & .1271 (.0091) & .1247 (.0115)\\
 & Flickr & GCN & .2197 (.0110) & .2215 (.0114) & .1386 (.0104) & .1397 (.0121)\\
 &  & PNA & .0963 (.0085) & .0948 (.0074) & .0923 (.0090) & .0891 (.0074)\\
\midrule
Exp.~4 & BlogCatalog & GCN & .1251 (.0187) & .1269 (.0220) & .1116 (.0087) & .1099 (.0040)\\
 & Flickr & GCN & .2108 (.0110) & .2121 (.0146) & .1350 (.0048) & .1383 (.0097)\\
\midrule
Breadth & Cora & GCN & .208 (.012) & .210 (.016) & .130 (.009) & .132 (.011)\\
 &  & PNA & .162 (.007) & .160 (.009) & .115 (.005) & .112 (.005)\\
 & Amazon-Computers & GCN & .142 (.014) & .141 (.013) & .110 (.018) & .108 (.017)\\
 &  & PNA & .089 (.016) & .083 (.010) & .085 (.009) & .086 (.010)\\
\bottomrule
\end{tabular}
\end{adjustbox}
\end{table*}

\subsection{Comparison with a prescribed exposure}
We compare the unknown-exposure adapters with the known-exposure TabPFN-v3
configurations. Without interference (Experiment~1), they perform at the
same level as the strongest known-exposure configurations
(Table~\ref{tab:unknown-exp1} versus Table~\ref{tab:pehe-exp1}). With
homogeneous effects (Experiment~2), their individual PEHE nearly matches the
known-exposure arms; their peer PEHE is higher, most clearly on Flickr,
partly because the allocation average adds Monte Carlo error that a
deterministic exposure contrast does not have.

Under structural heterogeneity (Experiment~3 and the cross-graph
diagnostic), the unknown-exposure adapters with the GCN covariate encoder
match the known-exposure GCN adapter on Experiment~3. With the PNA covariate
encoder, they come within about .01 of the known-exposure PNA adapter on
Flickr and Amazon-Computers for both estimands, and within about .02 on
BlogCatalog and .01 on Cora; their individual PEHE is below fixed diffusion
on all four graphs. Most of the gap to the known-exposure PNA adapter
therefore comes from the covariate encoder, not from the learned exposure.
The prescribed exposure is clearly better when it is exactly the
response-relevant one, as in Experiment~4, where the fixed aggregate is much
better than the learned treatment representation with the GCN covariate
encoder.

\subsection{Label budget and treatment overlap}
We repeat the label-budget and overlap sweeps of
Appendices~\ref{sec:label-budget} and~\ref{sec:overlap} with the GCN
covariate encoder (Table~\ref{tab:unknown-sens}). Individual PEHE improves
with more labels. It barely changes as overlap weakens; peer PEHE on BlogCatalog
rises at the weakest overlap.

\begin{table}[ht!]
\centering\small
\caption{Experiment~3 label-budget and conditional-treatment-overlap
sweeps for the TabPFN-v3 unknown-exposure adapters (GCN covariate encoder): held-out PEHE, mean
(sample SD) over five realizations.  Compare
Figure~\ref{fig:label-budget} and Table~\ref{tab:overlap}.  Lower is better.}
\label{tab:unknown-sens}
\begin{adjustbox}{max width=\linewidth}
\begin{tabular}{llrrrr}
\toprule
& & \multicolumn{2}{c}{Individual PEHE} & \multicolumn{2}{c}{Peer PEHE}\\
Graph & Condition & Self & Nbrs. & Self & Nbrs.\\
\midrule
BlogCatalog & 5\% labels & .209 (.031) & .203 (.032) & .248 (.065) & .220 (.063)\\
 & 10\% labels & .185 (.025) & .184 (.031) & .206 (.041) & .214 (.046)\\
 & 20\% labels & .168 (.028) & .169 (.026) & .162 (.015) & .159 (.014)\\
 & 40\% labels & .156 (.025) & .159 (.025) & .135 (.018) & .141 (.020)\\
 & 80\% labels & .150 (.027) & .149 (.028) & .124 (.017) & .134 (.026)\\
\midrule
Flickr & 5\% labels & .278 (.021) & .270 (.022) & .193 (.025) & .190 (.025)\\
 & 10\% labels & .255 (.024) & .269 (.019) & .171 (.012) & .192 (.029)\\
 & 20\% labels & .240 (.017) & .236 (.021) & .162 (.012) & .159 (.014)\\
 & 40\% labels & .225 (.011) & .228 (.010) & .149 (.011) & .150 (.015)\\
 & 80\% labels & .220 (.010) & .223 (.013) & .140 (.013) & .139 (.011)\\
\midrule
BlogCatalog & $T=1$ & .170 (.033) & .169 (.033) & .121 (.017) & .124 (.015)\\
 & $T=.1$ & .172 (.030) & .172 (.030) & .127 (.032) & .123 (.020)\\
 & $T=.05$ & .172 (.031) & .172 (.032) & .124 (.021) & .131 (.013)\\
 & $T=.02$ & .175 (.030) & .174 (.029) & .153 (.019) & .164 (.016)\\
\midrule
Flickr & $T=1$ & .227 (.015) & .224 (.015) & .129 (.013) & .135 (.014)\\
 & $T=.1$ & .226 (.015) & .228 (.014) & .127 (.014) & .130 (.016)\\
 & $T=.05$ & .227 (.011) & .228 (.013) & .129 (.014) & .126 (.015)\\
 & $T=.02$ & .235 (.016) & .232 (.014) & .131 (.012) & .134 (.009)\\
\bottomrule
\end{tabular}
\end{adjustbox}
\end{table}

\section{Theoretical results}
\subsection{Proof for Theorem~\ref{thm:exposure}}
\begin{proof}
Fix $i$, $a$, and $p$.  Let $W=\bigl((U_{X,j})_{j\in V},(U_{A,j})_{j\in V}\bigr)$.
Since $G$ is fixed, \eqref{eq:scm} makes $\boldsymbol{X}$ and $\boldsymbol{A}$
measurable functions of $W$.  Hence so are $X_i$, $H_i=h(i,G,\boldsymbol{X})$,
$A_i$, and $z_i=g(\boldsymbol{A}_{N(i)})$.  By
Assumption~\ref{as:noise}, $U_{Y,i}\indep W$ and $U_{Y,i}\sim P_U$.  We use the
following standard fact.  If $\xi\indep W$, $T=t(W)$, and $\phi$ is measurable
with $\mathbb{E}|\phi(\xi,T)|<\infty$, then
$\mathbb{E}[\phi(\xi,T)\mid T]=\psi(T)$ a.s., where
$\psi(t)=\mathbb{E}[\phi(\xi,t)]$.

\emph{Step 1: observed regression.}  By consistency and
Assumptions~\ref{as:nbr}, \ref{as:shared}, and~\ref{as:exposure},
\[
 Y_i=f_{Y,i}(A_i,\boldsymbol{A}_{N(i)},\boldsymbol{X},G,U_{Y,i})
 =f_Y(A_i,\boldsymbol{A}_{N(i)},X_i,H_i,U_{Y,i})
 =\bar f_Y(A_i,z_i,X_i,H_i,U_{Y,i}).
\]
Apply the fact with $\xi=U_{Y,i}$, $T=(A_i,z_i,X_i,H_i)$, and
$\phi=\bar f_Y$, using $\mathbb{E}|Y_i|<\infty$.  This gives
$\mathbb{E}[Y_i\mid A_i,z_i,X_i,H_i]=Q(A_i,z_i,X_i,H_i)$ a.s.  Let $z$ satisfy
$\rho_{p,i}(z)>0$.  By Assumption~\ref{as:pos},
$P(A_i=a,z_i=z\mid X_i,H_i)>0$ a.s.  The conditional expectation on the
left of \eqref{eq:id-regression} is therefore well defined for almost every
value of $(X_i,H_i)$.  On the event $\{A_i=a,z_i=z\}$ it equals
$Q(a,z,X_i,H_i)$, which proves \eqref{eq:id-regression}.  The argument uses
no restriction on the treatment equations $f_{A,j}$.  The treatment may
depend on $\boldsymbol{X}$ and $G$ through statistics that $H_i$ omits.

\emph{Step 2: policy mean.}  By Definition~\ref{def:policy} and
Assumptions~\ref{as:nbr}, \ref{as:shared}, and~\ref{as:exposure}, jointly with
$\boldsymbol{X}$,
\[
 Y_i^{\operatorname{do}(A_i=a),\pi_p}
 =\bar f_Y\bigl(a,\tilde Z_i,X_i,H_i,U_{Y,i}\bigr),\qquad
 \tilde Z_i=g(\tilde{\boldsymbol{A}}_{N(i)}).
\]
Since $\tilde{\boldsymbol{A}}_{-i}$ is independent of
$\boldsymbol{U}=(W,(U_{Y,j})_{j\in V})$, the variables
$\tilde Z_i$, $U_{Y,i}$, and $W$ are mutually independent.  The law of
$\tilde Z_i$ is $\rho_{p,i}$.  Apply the fact with
$\xi=(\tilde Z_i,U_{Y,i})$ and $T=\boldsymbol{X}$, using
$\mathbb{E}|Y_i^{\operatorname{do}(A_i=a),\pi_p}|<\infty$ and Fubini's
theorem.  Since $X_i$ and $H_i$ are functions of $\boldsymbol{X}$,
\begin{align*}
 \mu_i(a,p,\boldsymbol{X})
 &=\mathbb{E}\bigl[Y_i^{\operatorname{do}(A_i=a),\pi_p}\bigm|\boldsymbol{X}\bigr]\\
 &=\sum_z\rho_{p,i}(z)\int\bar f_Y(a,z,X_i,H_i,u)\,P_U(du)
 =\sum_z\rho_{p,i}(z)\,Q(a,z,X_i,H_i),
\end{align*}
where the sum runs over the finite support of $\rho_{p,i}$.  The right-hand
side depends on $\boldsymbol{X}$ only through $(X_i,H_i)$, because $Q$ is
common to all units and $\rho_{p,i}$ depends on $i$ only through $d_i$, a
function of $H_i$.  By the tower property, it therefore also equals
$\mathbb{E}[Y_i^{\operatorname{do}(A_i=a),\pi_p}\mid X_i,H_i]=\mu(a,p,X_i,H_i)$,
which proves $\mu_i(a,p,\boldsymbol{X})=\mu(a,p,X_i,H_i)$ and
\eqref{eq:id-exposure}.

\emph{Step 3: identification.}  By Step~1, every $Q(a,z,\cdot,\cdot)$
appearing in Step~2 equals the observed regression in
\eqref{eq:id-regression}.  The weights $\rho_{p,i}$ are known from $p$, $g$,
and $d_i$.  Moreover, $Q$ is the same function for every unit, and $d_i$ is a
function of $H_i$ by Assumption~\ref{as:shared}.  Therefore
\eqref{eq:id-exposure} expresses $\mu$ as a common functional of the
observed-data distribution.  The contrasts $\tau_D$ and $\tau_S$ are
differences of $\mu$ and are identified as well.
\end{proof}  

\section{Configuration and comparison scope}
\label{app:configuration}
Tables~\ref{tab:config-experiments}--\ref{tab:config-baselines} list the
data, protocol, and hyperparameters of every experiment. All methods share
each realization's fit/test split. Every trainable method selects its
stopping point on a 20\% validation subset of the fit pool, except
NetDeconfounder in Experiment~1, which follows its released protocol (200
epochs on the full fit pool). Baselines use their released or default
settings. Result manifests record software versions, seeds, per-seed scores,
and drivers.

\begin{table*}[ht!] 
\centering\scriptsize
\caption{Data and evaluation protocol by experiment.  ``Tab-FM inputs'' are
the covariates given to TabPFN, CausalPFN, GraphPFN, and the adapter
encoders; the MLP/GNN baselines and the raw-adjacency GCN adapter receive the
full covariate matrix where noted.}
\label{tab:config-experiments}
\begin{adjustbox}{max width=\linewidth} 
\begin{tabular}{lllll}
\toprule
& Exp.~1 & Exp.~2 & Exp.~3 & Exp.~4 (appendix)\\
\midrule
Graphs & BlogCatalog, Flickr & BlogCatalog, Flickr & BlogCatalog, Flickr & BlogCatalog, Flickr\\
Outcome model & \citet{guo2020network}, $\kappa\in\{.5,1,2\}$ & homogeneous & nonlinear, dispersion, two-hop & one-hop linear modifiers\\
Realizations & 10 released per setting & 5 (seeds 0--4) & 5 (seeds 0--4) & 5 (seeds 0--4)\\
Fit / test split & 80 / 20 & 80 / 20 (seed $10{,}000+s$) & as Exp.~2 & as Exp.~2\\
Tab-FM inputs & SVD-100 of $X_{100}$ & 10 LDA topics & 10 LDA topics & 10 LDA topics\\
MLP/GNN inputs & full row-normalized $X_{100}$ & 10 LDA topics & 10 LDA topics & 10 LDA topics\\
Treatment & released (logistic) & Bernoulli$(e_i)$ & Bernoulli$(e_i)$ & Bernoulli$(e_i)$\\
Exposure $z_i$ & none & treated neighbor share & treated neighbor share & treated neighbor share\\
Estimands & $\tau_D$ & $\tau_D$, $\tau_S(0;.7,.2)$ & $\tau_D$, $\tau_S(0;.7,.2)$ & $\tau_D$, $\tau_S(0;.7,.2)$\\
Adapter budget & small & small & large & small\\
\bottomrule
\end{tabular}
\end{adjustbox}
\end{table*} 

\begin{table*}[ht!]
\centering\scriptsize
\caption{Foundation-model and adapter settings.  The ``small'' and ``large''
adapter budgets are referenced in Table~\ref{tab:config-experiments}.}
\label{tab:config-fm}
\begin{adjustbox}{max width=\linewidth}
\begin{tabular}{lll}
\toprule
Component & Setting & Value\\
\midrule
Frozen TabPFN & package; versions & \texttt{tabpfn} 8.4.0; v2 and v3 checkpoints\\
& estimator & S-learner on $[\text{covariate block}, A_i, z_i]$; default ensemble size\\
& feature blocks & raw, aggregate, aggsum, aggsumlog, diffusion (1--3 hops)\\
\midrule
Adapter (all budgets) & optimizer & Adam, learning rate $10^{-3}$, gradient clipping 1.0\\
& encoder & 3 layers, GELU between layers, layer-normalized output\\
& training decoder & differentiable TabPFN, one estimator, weights frozen\\
& objective & factual squared error $+\;3\cdot\mathrm{MMD}^2$ (treated vs.\ control)\\
& context / query rows & 700 / 256 per update\\
& warm start & 200 Adam steps (lr $5\times10^{-3}$) toward diffusion-PCA features\\
& selection & validation loss every $\max(25,\text{steps}/6)$ updates\\
& final decoder & ordinary TabPFN on all fit rows, encoder frozen\\
Adapter, small budget & dimension / width / updates & 6 / 32 / 200\\
Adapter, large budget & dimension / width / updates & 24 / 96 / 2,000\\
\midrule
GCN & convolution & symmetric-normalized, with self-loops\\
GAT & convolution & 4 heads, averaged\\
GIN & convolution & two-layer GELU MLP\\
PNA & convolution & mean, min, max, std aggregators; identity, amplification, attenuation scalers\\
Raw-adjacency GCN & architecture & 2 layers, width and dimension 100, ReLU, dropout .1, unnormalized adjacency,\\
& & no output normalization, no warm start\\
\midrule
CausalPFN & package; checkpoint & \texttt{causalpfn} 0.1.4; \texttt{vdblm/causalpfn}\\
& inputs & same covariate blocks as TabPFN, exposure as a covariate; returns $\tau_D$ only\\
GraphPFN & model & released \texttt{graphpfn-1.3} checkpoint, in-context prediction on $[X_i, A_i, z_i]$\\
& preprocessing & PCA to $\min(64, d)$ dimensions\\
\bottomrule  
\end{tabular}
\end{adjustbox}
\end{table*}

\begin{table*}[ht!]
\centering\scriptsize
\caption{Network-causal and conventional baselines.  All neural baselines
use Adam, early stopping on the validation subset, and outcome
standardization within the fit pool.  Interference variants add the
exposure $z_i$ as an outcome-head input; ``penalty'' is the weight of the
listed balancing term.  $^\ast$NetDeconfounder uses the raw adjacency in
Experiment~1, where it runs its released protocol without early stopping, and
the row-normalized adjacency with self-loops in Experiments~2--4.
$^\dagger$15 leaves in the PNA ablation (Appendix~\ref{sec:pna-ablation}).}
\label{tab:config-baselines}
\begin{adjustbox}{max width=\linewidth}
\begin{tabular}{llrrrrrl}
\toprule
Method & Encoder & Width & Max epochs & Patience & Learning rate & Weight decay & Penalty\\
\midrule
NetDeconfounder & 2-layer GCN$^\ast$ & 100 & 200 & 60$^\ast$ & $10^{-2}$ & $10^{-5}$ & Wasserstein, $10^{-4}$\\
NetEstimator & GCN & 32 & 300 & 40 & $10^{-3}$ & $10^{-5}$ & adversarial on $A$ and $z$, .5 / .5\\
RRNet & GCN & 32 & 500 & 60 & $10^{-3}$ & $10^{-5}$ & reweighted Wasserstein, .1\\
TARNet & MLP (64-d representation) & 64 & 1,000 & 60 & $10^{-3}$ & $10^{-4}$ & none\\
CFR & MLP (64-d representation) & 64 & 1,000 & 60 & $10^{-3}$ & $10^{-4}$ & Wasserstein, 1\\
\midrule
Ridge & -- & -- & -- & -- & -- & -- & $\ell_2$, 1; standardized inputs\\
HistGB & trees, 31 leaves$^\dagger$ & -- & 300 iterations & none & .05 & -- & $\ell_2$, $10^{-3}$\\
XGBoost & depth-6 trees & -- & 500 trees & none & .05 & -- & $\ell_2$ 1; row/column subsample .8; min.\ child weight 5\\
\bottomrule
\end{tabular}
\end{adjustbox}
\end{table*}

\section{Node-level heterogeneity, degree, and support diagnostics}
\label{app:node-diagnostics}
\begin{figure*}[t]
\centering
\includegraphics[width=.98\textwidth]{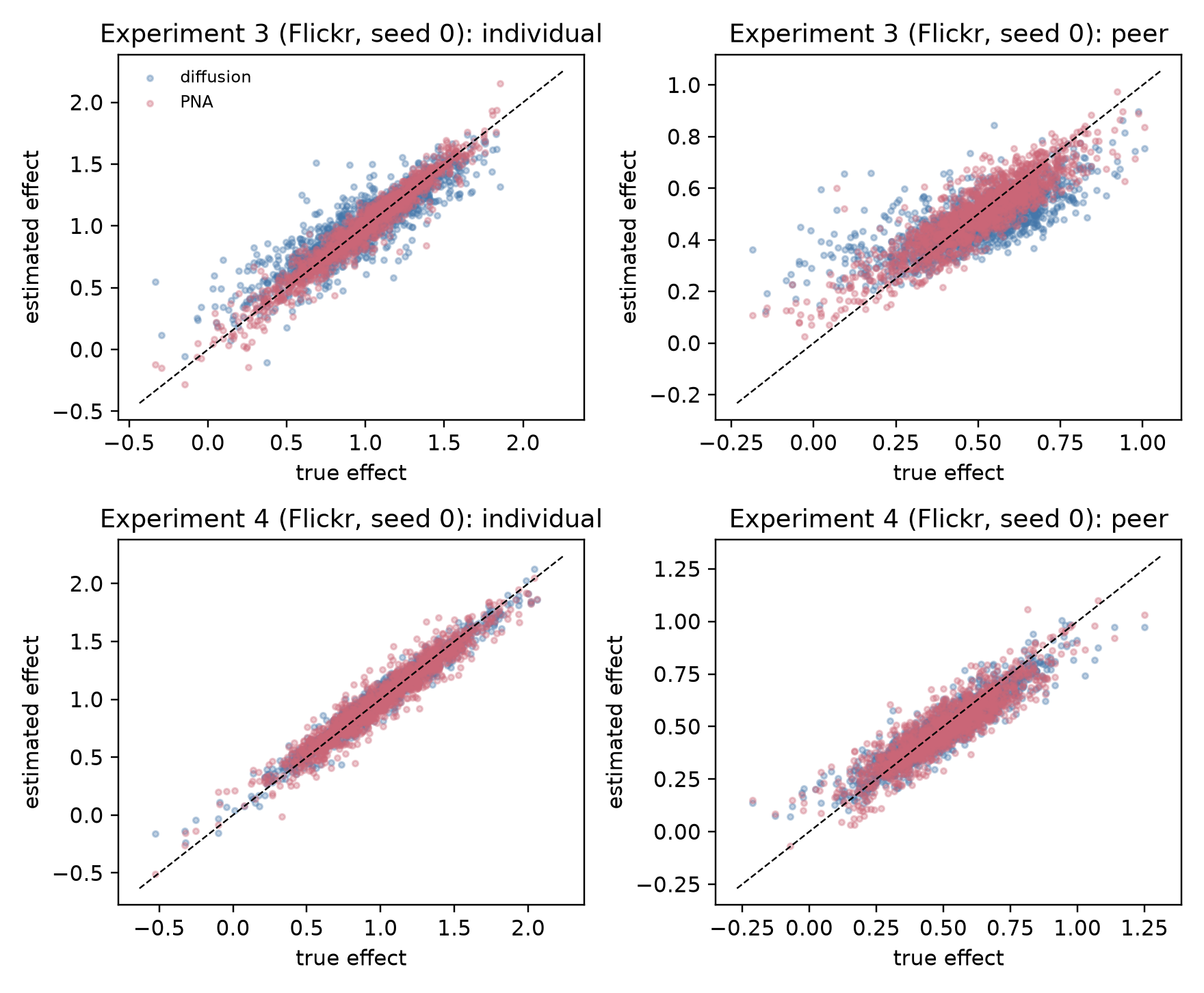}
\caption{True versus estimated held-out heterogeneous effects for Flickr seed
0.  Blue is frozen diffusion and red is the PNA adapter; the dashed line is
the diagonal.}
\label{fig:effect-scatter}
\end{figure*}

\begin{figure*}[t]
\centering
\includegraphics[width=.98\textwidth]{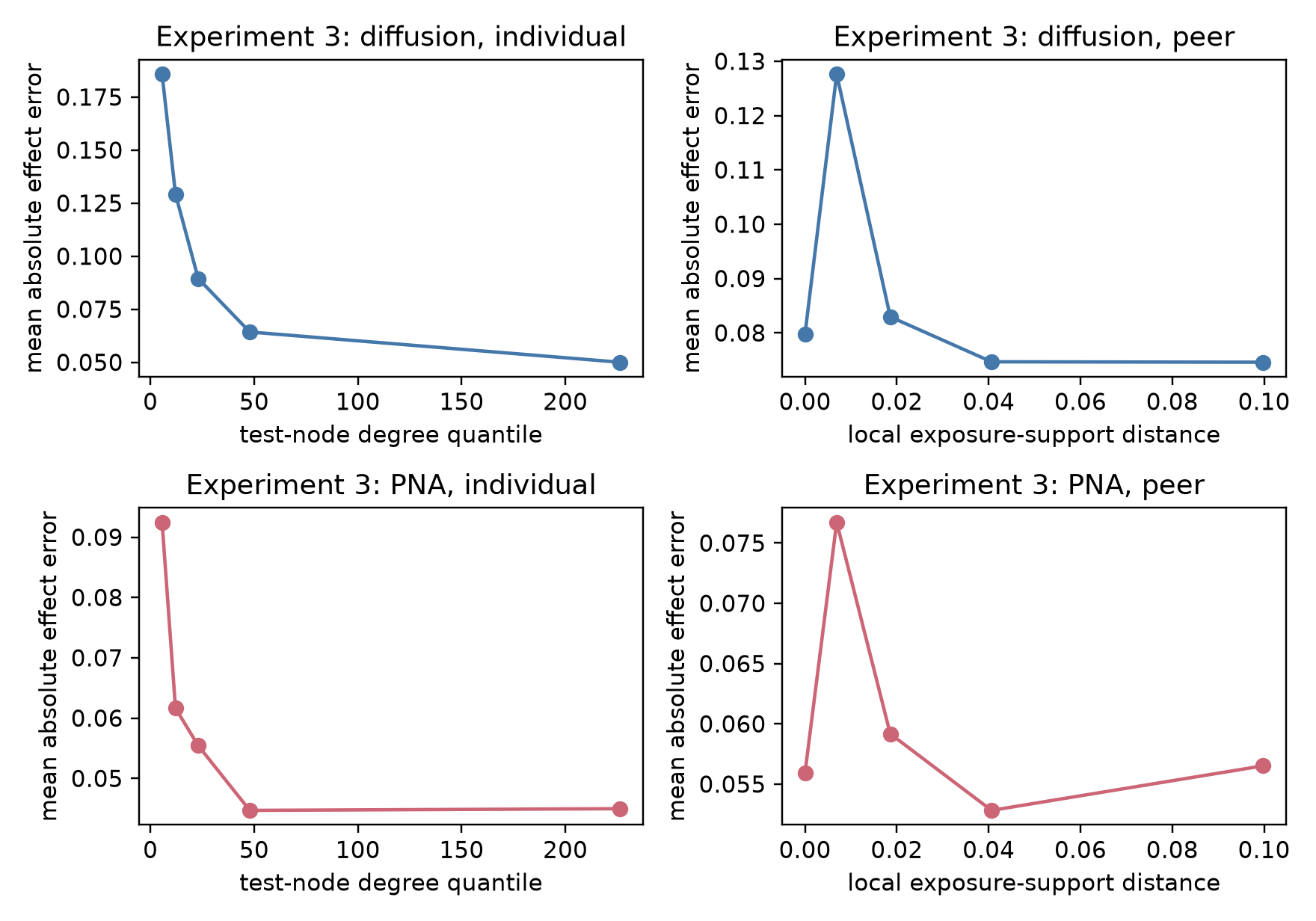}
\caption{Experiment~3 error slices for Flickr seed 0.  Left: individual
absolute-effect error by balanced degree quantiles.  Right: peer absolute-effect
error by balanced bins of degree-stratified exposure-support distance.}
\label{fig:error-slices}
\end{figure*}

Figures~\ref{fig:effect-scatter} and~\ref{fig:error-slices} examine
node-level estimates of frozen diffusion and the PNA adapter on one
realization (Flickr, seed 0). In Experiment~4, both methods track the true
individual and peer effects closely, as the fixed summary matches the DGP. In
Experiment~3, diffusion shrinks the peer effects strongly toward their mean,
whereas PNA largely preserves their spread and also tracks individual effects
more closely (Figure~\ref{fig:effect-scatter}). The PNA adapter's lower PEHE
thus reflects better recovery of node-level heterogeneity, not only a shift
in the mean effect. 

Figure~\ref{fig:error-slices} breaks the Experiment~3 errors down further.
Individual-effect error falls with degree for both methods, and PNA's
advantage is concentrated among low-degree nodes, where fixed neighborhood
summaries are least informative. Peer-effect error shows no systematic
trend with the distance from the queried exposures $p_0=.2$ and $p_1=.7$ to
the nearest observed exposures among fit-pool nodes of similar degree, so
the peer contrast shows no sign of extrapolation error.

\end{document}